\documentclass[a4paper,twocolumn,USenglish]{article}

\ifx\directlua\undefined\ifx\XeTeXcharclass\undefined
  \else\RequirePackage[no-math]{fontspec}[2017/03/31]\fi 
  \else\RequirePackage[no-math]{fontspec}[2017/03/31]\fi

\usepackage{amsmath,amssymb,amsfonts,mathrsfs}

\usepackage{amsthm}

\usepackage{hyperref}
\hypersetup{
    colorlinks=false,
    pdfborder={0 0 0},
    pdfborderstyle={/S/U/W 0},
}

 \usepackage[vmargin=2cm, hmargin=1.5cm]{geometry} 
 
	 \usepackage{lmodern}

	\usepackage{titling}  
	  \pretitle{\begin{center}   \sffamily\huge} 
 
  \posttitle{\par\end{center}\vspace{0em}}
  
  \preauthor{\begin{center}\sffamily\large} 
  \postauthor{\par\end{center}\vspace{0.5em}}

  \predate{} \date{} \postdate{}

  \usepackage{titlesec}   
	   \titleformat{\section}{ \sffamily\Large\bfseries}{\thesection}{1em}{} 
  \titleformat{\subsection}{\sffamily\normalsize\bfseries}{\thesubsection}{1em}{}
  \titleformat{\subsubsection}{\sffamily\normalsize\itshape}{\thesubsubsection}{1em}{}

\usepackage{fancyhdr}
\usepackage{caption}

 

\usepackage[T1]{fontenc}

\usepackage{enumitem}
\usepackage[numbers,square]{natbib}
\usepackage{color}

\usepackage{subfig}
\usepackage{tikz}
\usetikzlibrary{arrows.meta,bending,shadows,shapes.callouts}
\usetikzlibrary{calc} 
\usetikzlibrary{fit}
\usepackage{pgfplots}

\newtheoremstyle{dgdef_var}
  {.5\baselineskip}
  {.5\baselineskip}
  {\normalfont}
  {}
  {\sffamily\itshape}
  {.}
  {.5em}
  {\thmname{$\blacktriangleright$~#1}\thmnumber{~#2}\thmnote{~(#3)}} 

\theoremstyle{dgdef_var}

\newtheorem{definition}{Definition}[section]
\newtheorem{theorem}[definition]{Theorem} 
\newtheorem{remark}[definition]{Remark} 
\newtheorem{example}[definition]{Example} 
 
\newtheorem{lemma}[definition]{Lemma} 
\newtheorem{proposition}[definition]{Proposition}

\newcommand{\delay}[0]{h}

\newcommand{\fine}[0]{ \vspace{0pt}\hfill $\triangleleft$} 

\definecolor{col}{rgb}{0.5,0.5,0.5}
\newcommand{\bl}[1]{{\color{black}#1}}

\newcommand{\N}[1]{{\text{\scalebox{0.75}{$[#1]$}}}}

\newcommand{\absatz}[1]{
  \par\pagebreak[3]\bigskip                         
  \noindent \textbf{\textsf{#1}} 
  \\*[0.25em]                 
  \noindent\ignorespaces  
}

\begin{document}

\allowdisplaybreaks

		\author{Tessina H. Scholl\thanks{\sffamily The author is with the  Institute for Automation and Applied Informatics (IAI), Karlsruher Institute of Technology (KIT), Hermann-von-Helmholtz-Platz 1, 76344 Eggenstein-Leopoldshafen, Germany, Email: tessina.scholl@kit.edu}}
		\title{On a State-Space Realization of \\
				 Padé  Approximations  for Linear Systems with a Delay: \\
				The Legendre-Tau Discretization}

\maketitle
\thispagestyle{fancy} 
\absatz{Abstract}
This article considers linear time-invariant systems with a discrete delay that may occur in both the state and the output equation. Its main result shows that the Legendre-tau discretization of this system class provides a state-space realization of the standard Padé-based approximation of the transfer function. Before presenting this result, the article provides an introduction  to both underlying approaches: on the one hand, in the frequency domain, the rational approximation of the time-delay system transfer function via a substitution of the exponential terms by their all-pass Padé approximants; on the other hand, in the time domain, the discretization of the infinite-dimensional dynamics via the Legendre-tau method. 
The evaluation of the $H_\infty$-norm is considered as an example application.  
\\[2em]\noindent\textbf{\textsf{Keywords:}} {\itshape time-delay system, Padé approximation, spectral method, Legendre-tau method, $H_\infty$-norm}

\section{Introduction}

A delay $\delay>0$ in a closed-loop control system  typically leads, in the time domain, to a retarded functional differential equation of the form $\dot x(t)=f(x(t),x(t-\delay))$. The right-hand side may contain nonlinearities or uncertainties, which, in our setting, might stem from both the plant and the controller. In a stability analysis, it can be particularly helpful to decompose  the system as 
\begin{align} \label{eq:sys}
\dot x(t)=A_0 x(t)+ A_1 x(t-\delay) + B \, a\big(C_0 x(t)+ C_1 x(t-\delay)\big)
\end{align}
with  a linear part defined via $A_0, A_1 \in \mathbb R^{n\times n}$ and with a nonlinear or uncertain mapping $a\colon \mathbb R^p\to \mathbb R^m$, where $B \in \mathbb R^{n\times m}$ specifies how this term enters the state equation, and $C_0, C_1 \in \mathbb R^{p\times n}$ specify its dependence on the state.  System (\ref{eq:sys}) can be seen as the combination of a linear time-invariant (LTI) system with a delay in the state and output equations 
\begin{subequations}\label{eq:LTI}
\begin{align}
\dot x(t)&= A_0 x(t)+ A_1 x(t-\delay) + B u(t) \label{eq:LTIdotx}
\\
y(t)&= C_0 x(t)+ C_1 x(t-\delay)\label{eq:LTIy}
\end{align}
\end{subequations}
as one part and  a nonlinear or uncertain relationship $u=a(y)$ as a second part.  This Lur'e or robustness representation facilitates  constraints on $y\mapsto a(y)$ that preserve stability under suitable assumptions. For instance, a small-gain constraint $\|a(y)\|_2\leq \tilde \gamma \|y\|_2$ with a slope $\tilde \gamma<1/\|G\|_{H_\infty}$  bounded by the reciprocal $H_\infty$-norm of 
\begin{align}\label{eq:G}
G(s)= (C_0 + C_1 \mathrm e^{-s\delay}) (s I_n - A_0 - A_1 \mathrm e ^{-s\delay})^{-1} B,
\end{align}
can be derived. 
Such considerations draw upon a frequency domain criterion, but, through considerations related to the Kalman--Yakubovich--Popov (KYP) lemma,  also admit a time-domain derivation. They are thus the main motivation to address in this paper the numerical handling of  (\ref{eq:G}) while also keeping the time-domain interpretation in terms of (\ref{eq:LTI}) in mind. Nevertheless, results in this paper might also be of interest in other applications.

On the one hand, for easier handling of transfer functions that involve exponential terms due to delays like (\ref{eq:G}), 
control engineering textbooks commonly introduce the rational approximation of the exponential terms using an all-pass Padé approximation \cite{Reinschke.2006,Lunze.2020b}. The 
associated theoretical advantages \cite{Glover.1991}, however, are limited in practice by the fact that, due to numerical problems, higher orders are not recommended in standard implementations \cite{Lunze.2020b,Matlab.2026}. Moreover, when a time-domain representation of the system is desired, it is unclear how the initial vector of a generic state-space realization of the Padé-based approximated transfer function is related to the initial state of the time-delay system. 

On the other hand, for easier handling of time-domain LTI systems with delays like (\ref{eq:LTI}), there are methods that lead to a finite-dimensional state-space description. In particular, spectral methods such as Chebyshev collocation, also referred to as pseudospectral method, \cite{Breda.2005,Breda.2016,Wu.2012,Breda.2023b} and Legendre tau \cite{Ito.1987,Scholl.2024,Scholl.2025,Provoost.2024,Provoost.2026} have gained considerable interest in recent years. The  resulting finite-dimensional state-space system naturally yields a rational transfer function.  

For the considered system class, this article proves that 
 the rational transfer function from the Legendre-tau method coincides with the aforementioned rational  approximation of $G$ that is obtained by substituting the exponential terms in  (\ref{eq:G}) by their all-pass Padé approximants. In other words, the Legendre-tau discretization of~(\ref{eq:LTI}) represents a state-space realization   of the Padé-based rational approximation of (\ref{eq:G}). Parts of this article are based on the author's dissertation \cite{Scholl.2024c}. 
With regard to the characteristic equation, related results can be found in \cite{Ito.1985,Bajodek.2021}. An equivalence result for the transfer function was derived independently of  \cite{Scholl.2024c} in \cite{Provoost.2024} using a different methodological approach; however, it does not account for the delay in the output equation, which is important for the   application discussed above. 

The Legendre-tau state-space system can also be formulated for high orders of approximation with minimal implementation effort \cite{Scholl.2024}. Furthermore, in contrast to a generic state-space realization of the Padé-based approximation, the Legendre-tau discretization comes with a direct relation to the  dynamics of the function-valued state 
\begin{align}\label{eq:xt}
x_t(\theta)=x(t+\theta), \quad \theta\in [-\delay,0]
\end{align} 
from~(\ref{eq:LTI}) \cite{Scholl.2025}. Therefore,   it can be made explicit how the  vector-valued initial state of the Legendre-tau system is related to the function-valued initial state $x_0$ of the delay system. Moreover, the relation to the operator-valued description of the time-delay state dynamics is particularly relevant in the discussed application when a KYP-related link between frequency-domain methods and Lyapunov-based analysis in the time domain is to be utilized \cite{Scholl.2026}. 

The article is structured as follows. 
First, Sec.~\ref{sec:PadeBasedGN} introduces the Padé-based approximation of the transfer function. Then  Sec.~\ref{sec:LegendreTau} introduces the Legendre-tau discretization. In Sec.~\ref{sec:mainresult}, the transfer function equivalence is proven.  Finally, Sec.~\ref{sec:application} discusses an exemplary application,  before Sec.~\ref{sec:Conclusion} concludes the paper.

\textit{Notation.}
 The space of continuous $\mathbb R^n$-valued functions on   $[a,b]\subset \mathbb R$ is denoted by $C([a,b],\mathbb R^n)$ or, in short, $C$.  The space of square integrable $\mathbb R^n$-valued functions is $L_2([a,b],\mathbb R^n)$ or, in short, $L_2$. $M_2$ is the product space $M_2=L_2\times \mathbb R^n$ with inner product $\left\langle (\phi_1 , r_1)
,
(\phi_2 , r_2)
\right \rangle_{M_2}
= \int_{a}^b \!  (\phi_2(\theta))^\top \phi_1(\theta)  \,\mathrm d \theta
+r_2^\top r_1$, and $AC$ stands for absolutely continuous. The adjoint of an operator $\mathscr A$ is denoted by $\mathscr A^*$.   Given $M\in \mathbb C^{p\times m}$,  $\|M\|_2$ denotes the spectral norm, i.e., the largest singular value.
Given an interval $[a,b]\subset \mathbb R$, a saturation of $y\in \mathbb R$ is denoted by $\mathrm{sat}_{[a,b]} (y)=\max\{a,\min\{b,y\}\}$. Moreover,  $\delta^k_{\;j}=\delta^{\;k}_{j}=:\delta_j^k$, where $\delta_j^k = 1$ if $j=k$ and $0$ otherwise.
For $M\in \mathbb C^{q\times r}$, we denote by $M_-\in \mathbb C^{(q-1)\times r}$ the matrix obtained by deleting the last row of $M$. Unless stated otherwise,  approximation orders are assumed to be $N\in \mathbb N_{\geq 0}$.

\section{Padé-based approximation of the transfer function}\label{sec:PadeBasedGN}
This section introduces the Padé-based rational approximation of the transfer function (\ref{eq:G}). 
We use the term ``Padé-based'' approximation to emphasize that this  widely used approximation does not refer to a Padé approximation of the overall transfer function $s\mapsto G(s)$ but to a Padé approximation of the involved exponential terms $s\mapsto \mathrm e^{-s\delay}$. 

\subsection{Padé approximation of a function}
\begin{definition}[{Type $[M/N]$ Padé approximation \cite{Trefethen.2019}}]
Let $f\colon \mathbb C\to \mathbb C$ be analytic in a neighborhood of the origin. A rational function
\begin{align} \label{eq:PadeDefRat}
\mathcal P_{[M/N]} f(z) &=
\frac{\beta_0+\beta_1 z + \cdots + \beta_M z^M}{\alpha_0+\alpha_1 z +\cdots +\alpha_N z^N} 
\end{align}
with $\alpha_0\neq 0$, which does not involve a pole-zero cancellation, is called a type $[M/N]$ Padé approximant of $f$ if 
\begin{align} \label{eq:PadeDef}
f(z) &= \mathcal P_{[M/N]} f(z)+ O(z^{M+N+1}). 
\\[-2.75em]\nonumber 
\end{align} 
\fine
\end{definition} 
The definition via a higher-order remainder resembles a Taylor approximation about $z_0=0$. In fact, being a polynomial 
$
\mathcal T_{[M]} f(z) =
\beta_0+\beta_1 z + \cdots + \beta_M z^M
$ 
such that
$
f(z) = \mathcal T_{[M]} f(z)+ O(z^{M+1})$, 
the Taylor approximation $\mathcal T_{[M]} f$ can be interpreted as a special case of Padé approximation with $N=0$. In this special case, the numerator coefficients $\{\beta_0,\ldots, \beta_M\}$ coincide with the first coefficients $\{c_0,\ldots,c_M\}$ of the Taylor series, on which the following remark relies.

\begin{remark}[{System of equations for the coefficients\label{rem:PadeEquationSystem}}]
Clearly, once the Taylor series about zero (Maclaurin series) $f(z)=c_0+c_1  z +\ldots$ is known, obtaining $\mathcal T_{[M]} f$ is only a matter of truncating the series. 
However, even if $N\neq 0$,  the Padé approximant  can directly be constructed  from the Taylor coefficients $(c_0,c_1,\ldots, c_{M+N})$.  
To this end, (\ref{eq:PadeDef}) is multiplied by the unknown denominator polynomial from~(\ref{eq:PadeDefRat}). Comparing coefficients of $1,z,z^2,\ldots, z^{M+N}$ in 
\begin{align*}
&\overbrace{(c_0+c_1 z + \ldots)}^{f(z)} (\alpha_0 + \alpha_1z + \dots + \alpha_N z^N) 
\\*
&\qquad = \beta_0+\beta_1 z + \ldots + \beta_M z^M   + O(z^{M+N+1}) , 
\end{align*}
a system of equations arises, which can be represented using a Toeplitz matrix with $(c_0,\ldots,c_{M+N})$ in the first column.  While the denominator coefficients $(\alpha_0,\ldots,\alpha_N)$ are to be chosen from the null space of the $N$ lower rows of this Toeplitz matrix, the numerator coefficients $(\beta_0,\ldots,\beta_M)$ follow from a matrix multiplication with the remaining $M+1$ upper rows, see  \cite[Thm.~27.3]{Trefethen.2019}. \fine
\end{remark}

\subsection{Padé approximation of the exponential function}
We are interested in the Padé approximation of the exponential function with $M=N$. In this case, a solution of the system of equations described in Rem.~\ref{rem:PadeEquationSystem} is available in closed form. 
\begin{lemma}[{Type $[N/N]$ Padé approximant of $\mathrm{exp}$}\label{lem:PadeExp}]
\begin{align} 
\mathcal P_{[N/N]}\mathrm{exp}(z)=\frac{\upsilon_N(z)}{\upsilon_N(-z)} , \quad  \upsilon_N(z)&:= \sum_{k=0}^N \beta_{k}  z^k
\label{eq:AllpassPadeDef}
\\
\text{with coefficients } \beta_{k}  &=  \frac{(2N-k)!}{(2N)!} {N\choose k}, \nonumber 
\end{align}
where ${{N\choose k}}={\frac{N!}{k!(N-k)!}}$. 
\fine
\end{lemma}
As an example, we consider the result for $N=4$.  It should be noted that for very large values of $N$, the monomial coefficients vary over several orders of magnitude, which, with a straightforward implementation, may lead to numerical problems. 
\begin{example} 
For a given delay value $\delay>0$, the transfer function (\ref{eq:G}) involves terms $f(s)=\mathrm{e}^{-s\delay}$. The type $[4/4]$ Padé approximation of these terms becomes  
\begin{align}
&\mathcal P_{[4/4]}\mathrm{exp}(-s\delay)
\nonumber \\
 &=\frac{ 1+\tfrac 1 2 (-s\delay) + \tfrac 3 {28} (-s\delay)^2+\tfrac 1 {84} (-s\delay)^3 + \tfrac 1 {1680} (-s\delay)^4}
{ 1-\tfrac 1 2 (-s\delay) + \tfrac 3 {28} (-s\delay)^2-\tfrac 1 {84} (-s\delay)^3 + \tfrac 1 {1680} (-s\delay)^4}
\nonumber \\[1em]
&= 
\frac{1680-840 \delay s+180\delay^2s^2-20\delay^3s^3 +\delay^4s^4}
{1680+840 \delay s+180\delay^2s^2 +20\delay^3s^3
+\delay^4s^4 } . \label{eq:padeexample} 
\end{align}
\fine
\end{example}
  Due to the  all-pass character of the resulting rational function, the type $[N/N]$ Padé approximation of the exponential function is also called {\itshape all-pass Padé approximation}. 
	
	Notably, this all-pass behavior causes the image of the Nyquist plot of the all-pass Padé approximation to coincide with  the image of the Nyquist plot of the exponential function, i.e., the unit circle. Though being equal in amplitude $\vert \mathrm e^{-\mathrm i \omega \delay}\vert = 1$, the phase behavior can at high frequencies $\omega$ no longer keep up with the linearly decreasing phase $\mathrm{arg}(\mathrm e^{-\mathrm i \omega \delay})\equiv -\omega \delay  \;\; \pmod{2\pi}$. 
	Nevertheless, due to the common unit circle Nyquist plot image, the error remains bounded by the unit circle diameter. 
	
\begin{lemma}[Frequency response error bound {\cite[Prop.~3.3]{Glover.1991}}\label{lem:errorbound}]
Consider $\mathrm e^{-\mathrm i \omega \delay}$ with a  delay parameter $\delay>0$. The frequency response error of the $[N/N]$ Padé approximant  at $\omega\in \mathbb R$ with $N\in \mathbb N_{>0}$ 
 is  bounded by
\begin{align*}
\big\vert \mathrm e^{-\mathrm i \omega \delay}
-
\mathcal P_{[N/N]} \mathrm{exp}(-\mathrm i \omega \delay)\big\vert
&\leq 2 \,
\mathrm{sat}_{[0,1]}\left(\left\vert \frac{\omega }{\omega_N}\right \vert ^{2N+1} \right),
\end{align*}
where $\omega_N$ is a critical frequency that depends  on $N$ via 
\begin{align*}
 \omega_N&:= \frac \mu {\delay} N, 
\end{align*}
with constant $\mu=2 \sqrt{ \mathrm e^{-1}\sqrt 2}\approx  1.4426$. \fine
\end{lemma}
The availability of such an error bound is a major advantage of the Padé approximation. A Taylor polynomial also provides a suitable local approximation near the origin. However, its improper character leads to an unbounded error in amplitude for large frequencies. 

\subsection{{Padé-based approximation of $G$}}
The classical Padé-based approximation of the transfer function (\ref{eq:G}) is obtained by replacing the involved exponential terms by their all-pass Padé approximants.
\begin{definition}[Padé-based rational approximation of $G$\label{def:PadeBased}] 
The Padé-based approximation of the transfer function $G(s)$ from (\ref{eq:G}) with approximation order $N\in \mathbb N_{\geq 0}$ is 
\begin{align*} 
G_{\mathcal P}^\N{N}(s)&:=\Big(C_0 + C_1 \mathcal P_{[N/N]}  \mathrm{exp}(-s\delay)\Big) 
\\*
&\qquad 
\Big(s I_n - A_0 - A_1 \mathcal P_{[N/N]}   \mathrm{exp}(-s\delay)\Big)^{-1} B,   
\end{align*}
where $\mathcal P_{[N/N]}   \mathrm{exp}$ is defined in Lemma~\ref{lem:PadeExp}.
\fine
\end{definition}
Due to  the strict properness of $G$, the constant error bound from Lemma~\ref{lem:errorbound} for high frequencies does not hamper uniform convergence\footnote{For a more detailed evaluation of the convergence rate in terms of relative degrees of $G_{ij}(s)$, the reader is referred to \cite{Glover.1991}. } of  the approximation error $\|G(\mathrm i\omega)-G_{\mathcal P}^\N{N}(\mathrm i\omega)\|_2$ to zero over the entire frequency range. 
\begin{lemma}[{Uniform convergence of $G_{\mathcal P}^\N{N}(\mathrm i \omega)$ \cite[Prop.~4.2]{Glover.1991}}\label{lem:uniformConv}]
Assume $G$ does not have poles on the imaginary axis. Then
\begin{align}
\sup_{\omega\in \mathbb R} \|G(\mathrm i \omega) - G_{\mathcal P}^\N{N}(\mathrm i \omega)\|_2 \to 0 \quad \text{as  } N\to \infty.
\end{align}
\fine
\end{lemma}

As a result, $G(s)$ satisfies a given strict frequency-domain criterion that is robust with respect to uniform perturbations if and only if its Padé-based approximation $G_{\mathcal P}^\N{N}(s)$ satisfies the criterion with a sufficiently high approximation order $N$. This observation makes $G_{\mathcal P}^\N{N}(s)$ particularly interesting for the applications discussed in the introduction.

\section{Legendre-tau discretization of the time-domain LTI system}\label{sec:LegendreTau}

To derive a finite-dimensional  approximation of the time-delay system in the time domain, we first introduce the infinite-dimensional description of its state dynamics.  

\subsection{Infinite-dimensional state dynamics} \label{sec:infinitedimDyn}
The right-hand side of the time-delay system (\ref{eq:sys}) describes $\dot x(t)$. Thus, it  does not provide the time derivative of the overall function-valued state $x_t(\theta)$, which by (\ref{eq:xt}) is defined on $\theta\in [-\delay,0]$. It  only describes the time derivative of the boundary value $x_t(0)=x(t)\in \mathbb R^n$  at $\theta=0$. 
\begin{remark}[PDE description of the state dynamics]
Considering both $t$ and $\theta$ as independent variables, $x_t(\theta)=x(t+\theta)$ has equal partial derivatives with respect to both $t$ and $\theta$. Therefore, the map 
\begin{align}\label{eq:tthetamap}
(t,\theta)\mapsto x_t(\theta)=x(t+\theta)\in \mathbb R^n
\end{align}
 (with a slight abuse of notation, we do not introduce a new function name) satisfies the PDE 
\begin{subequations}\label{eq:PDE_Cauchy} 
\begin{align}
\frac{\partial}{\partial t} x_t(\theta) &= \frac{\partial}{\partial \theta} x_t(\theta), &\; \theta &\in [-\delay,0), \,& t&> 0.    \label{eq:PDE}
\end{align}
The time-delay system (\ref{eq:LTI}) itself only takes the role of a  nonlocal dynamic boundary condition that involves both the boundary $\theta=0$ and $\theta=-\delay$
\begin{align}\label{eq:BC}
\frac{\partial}{\partial t} x_t(0) &= A_0 x_t(0)+ A_1 x_t(-\delay)+ Bu(t), &  t&> 0.   
\end{align}
Moreover, an initial function $x_0(\theta)$ for the time-delay system becomes the  initial condition of the PDE at $t=0$. 
The finite-dimensional output is derived from the distributed state (\ref{eq:tthetamap}) via pointwise evaluations at $\theta=0$ and $\theta=-\delay$ in 
$y(t) = C_0 x_t(0) + C_1 x_t(-\delay)$. 
\end{subequations} \fine
\end{remark}

Considering (in contrast to (\ref{eq:tthetamap}))  only $t$ as independent variable,   
\begin{align}
t\mapsto x_t(\cdot)\in C([-\delay,0],\mathbb R^n)
\end{align}
describes at any time $t\geq 0$ the function-valued state, which  
 obeys an abstract differential equation on the function space $C([-\delay,0],\mathbb R^n)=:C$, see \cite{Breda.2015}. To simplify the considerations, the pair of  state and   endpoint 
\begin{align}
t\mapsto (x_t(\cdot), x_t(0))\in C\times \mathbb R^n \subset L_2\times \mathbb R^n =: M_2
\end{align} 
can also be considered as an element of the Hilbert space $L_2\times \mathbb R^n$. Using that embedding, an abstract differential equation on $M_2=L_2\times \mathbb R^n$ arises, 
\begin{align}
\frac{\mathrm d}{\mathrm d t} \begin{bmatrix}
{  x_t(\cdot)} \\ x_t(0) 
\end{bmatrix} &= \overbrace{ \begin{bmatrix}
{ x_t'(\cdot)} \\ A_0 x_t(0) + A_1{ x_t( { -\delay})}
\end{bmatrix}}
^{
\mathscr A \left[\begin{smallmatrix}
 x_t(\cdot) \\ x_t(0) 
\end{smallmatrix}\right]
}
+
 \overbrace{ 
\begin{bmatrix}
  0 \\ B u(t)
\end{bmatrix}
}^{\mathscr B u(t)}
\nonumber \\
y(t) &=  \underbrace{C_0 x_t(0) + C_1{ x_t( { -\delay})}
}
_{
\mathscr C \left[\begin{smallmatrix}
 x_t(\cdot) \\ x_t(0) 
\end{smallmatrix}\right]
},
\label{eq:abstractLTI}
\end{align}
which in the first component mirrors (\ref{eq:PDE}) and in the second component mirrors (\ref{eq:BC}). 
The involved operators are defined as follows. 
\begin{definition}[Abstract LTI system on $M_2$\label{def:infiniteDimOperators}]
\begin{align*}
&\mathscr A \colon D(\mathscr A) \to M_2; \;\;   
\begin{bmatrix} \phi \\ r \end{bmatrix} \mapsto \mathscr A  \! \begin{bmatrix} \phi \\ r \end{bmatrix}  
 =
 \begin{bmatrix}   \phi'   \\ A_0  r + A_1 \phi(  -\delay ) 
 \end{bmatrix}  ,
\\
&\qquad
D(\mathscr A )= \big\{\left[\begin{smallmatrix} \phi \\ r 
 \end{smallmatrix} \right] \in M_2: 
r=\phi(0), \phi'\in L_2, \phi\in AC \big \} 
\\
&\mathscr B \colon \mathbb R^m \to M_2; \quad 
u\mapsto \mathscr B   u  
 =
 \begin{bmatrix}  0   \\ Bu
 \end{bmatrix} 
\\
&\mathscr C \colon  D(\mathscr A) \to  \mathbb R^p ; \quad 
 \begin{bmatrix} \phi \\ r \end{bmatrix} \mapsto \mathscr C   \begin{bmatrix} \phi \\ r \end{bmatrix}   
 =
 C_0 r + C_1 \phi(-\delay).
\end{align*}
\fine
\end{definition}
See \cite{Curtain.2020} for further details on the operator $\mathscr A$, which is the infinitesimal generator of a $C_0$-semigroup of solution operators for the autonomous part of the system\footnote{Due to the pointwise evaluation   $\phi(-\delay)$, the output operator $\mathscr C$ is not bounded in $M_2$, which is why $(\mathscr A,\mathscr B, \mathscr C)$ does not belong to the class of state linear systems defined in \cite[Def.~6.1.1]{Curtain.2020}}.  
\subsection{Polynomial approximation}
Spectral methods such as the Legendre-tau method rely on a polynomial approximation of the state, see \cite{Hesthaven.2007} for an overview. That is, at any time $t$ the state function $x_t(\theta)$ is to be approximated by a polynomial $x_t^{\N{N}}(\theta)$, which is defined on $\theta\in [-\delay,0]$. The approximation order $N$ describes the maximum degree of that polynomial. 

The natural choice of basis polynomials for the Legendre-tau method are Legendre polynomials $p_k\colon [-1,1]\to \mathbb R$, $k\in\{0,\ldots,N\}$. These are composed with
\begin{align}\label{eq:vartheta}
\vartheta\colon [-\delay,0]\to [-1,1]; \quad \theta\mapsto \vartheta(\theta):=\frac 2 \delay \theta+1  
\end{align}  
 to get basis polynomials 
\begin{align}\label{eq:scaledShiftedLeg}
p_k(\vartheta(\cdot))\colon [-\delay,0]\to \mathbb R
\end{align}
 on the desired domain. We use the standard normalization of Legendre polynomials, which satisfy
\begin{align}
 \label{eq:pkright} 
 p_k(\underbrace{\vartheta(-\delay)}_{-1})=(-1)^k, \qquad p_k(\underbrace{\vartheta(0)}_1)=1  
\end{align}
at the boundaries. 
Altogether, the state approximation at time $t\geq 0$ can be expressed in terms of  vector-valued coefficients $x_c^k(t)\in \mathbb R^n$, $k\in\{0,\ldots,N\}$, of the $N+1$ basis polynomials $ p_k(\vartheta(\cdot))$, 
\begin{align}\label{eq:xtN}
x_t^{\N{N}}(\theta)= \sum_{k=0}^N x_c^k(t)\; p_k(\vartheta(\theta)). 
\end{align}

\subsection{Treatment of initial data}\label{sec:initialdata}
 As a first step, it makes sense to consider how to handle non-polynomial initial functions  $x_0(\theta)=\phi(\theta)$. 

To obtain the coefficients $(c_0,\ldots,c_N)$  for a polynomial approximation 
\begin{align} \label{eq:initialApproxLeg}
\phi^{[N]}(\theta)=\sum_{k=0}^N c_{k} p_k(\vartheta(\theta)) , 
\end{align}
it would be straightforward to use a truncation of the Legendre series representation of the given function 
\begin{align}
\phi(\theta)=\sum_{k=0}^\infty c_{L_2,k} p_k(\vartheta(\theta)).  
\end{align}
 A truncation, in fact, provides the $L_2$-optimal polynomial approximation of $\phi$. However, then, i.e., with $c_k=c_{L_2,k}$ in (\ref{eq:initialApproxLeg}) for $k=0,\ldots,N$,  the value at $\theta=0$
\begin{align}\label{eq:initialvalueLeg}
\phi^{[N]}(0)=\sum_{k=0}^{N} c_k p_k(\vartheta(0))\stackrel{(\ref{eq:pkright})}=\sum_{k=0}^N c_k
\end{align}
 might deviate from $\phi(0)$. Due to the special role of $x_0(0)$, which by $x_t(\theta)=x(t+\theta)$ prescribes $x(0)$  in the time-delay system, such an error is to be avoided. Therefore,  the last coefficient $c_N$ is modified in such a way that 
\begin{align}
\phi^{[N]}(0)\stackrel ! =\phi(0).
\end{align}
That is, to obtain the desired sum in (\ref{eq:initialvalueLeg}), the existing sum $\sum_{k=0}^{N-1} c_{L_2,k}$ is compensated and the desired value is added in the last component of 
\begin{align} 
&\phi^{[N]}(\theta)\label{eq:x0N}
\\
&= \begin{bmatrix} p_0(\vartheta(\theta)) & \cdots & p_N(\vartheta(\theta)) \end{bmatrix} 
\begin{bmatrix}   c_{L_2,0} \\\vdots \\  c_{L_2,N-1} \\ -\sum_{k=0}^{N-1} c_{L_2,k} +   x_0(0)  \end{bmatrix}. \nonumber
\end{align}
We denote the operator that yields the polynomial $\phi^{[N]}(\theta)$ defined in (\ref{eq:x0N})  and its endpoint $\phi^{[N]}(0)$ from an arbitrary initial function and its endpoint\footnote{Without loss of generality, we can use the notation $(\phi,\phi(0))$ for any element of $M_2$. Indeed, for any $(\psi, r)\in M_2$, we have that $(\psi, r)\stackrel{M_2}= (\phi,\phi(0))$ (i.e., $\psi$ and $\phi$ are $L_2$-equivalent) where $\phi$ is piecewise defined by $\phi(\theta):= \left\{\begin{array}{ll} \psi(\theta), & \theta<0\\ r, & \theta=0\end{array}\right.$.} by  $\mathrm{Proj}_{\mathrm{cont}}^\N{N}\colon M_2 \to D(\mathscr A)$, 
\begin{align}\label{eq:ProjCont}
 \mathrm{Proj}_{\mathrm{cont}}^\N{N} \begin{bmatrix} \phi(\cdot) \\ \phi (0)\end{bmatrix} = \begin{bmatrix} \phi^{[N]}(\cdot) \\ \phi^{[N]} (0)\end{bmatrix}.
\end{align}

 \subsection{The Legendre differentiation matrix}
The main ingredient of $\mathscr A$ is the differentiation operator. In the Legendre-tau method, the latter is applied to the result of the above projection, i.e., to a polynomial. 

 For simplicity, consider first a scalar polynomial $g(\theta)$  of degree $N$ or less that is expressed in terms of basis polynomials $\{\tilde p_0(\theta), \ldots, \tilde p_N(\theta)\}$ (for instance Legendre basis polynomials $\tilde p_k(\theta)=p_k(\theta)$ on $[-1,1]$ or scaled and shifted Legendre basis polynomials $\tilde p_k(\theta)=p_k(\vartheta(\theta))$ on $[-\delay,0]$), 
\begin{align} \label{eq:polysumbasis}
g(\theta)&=\sum_{k=0}^N c_k \tilde p_k(\theta)=\begin{bmatrix} 
 \tilde p_0(\theta) & \cdots & \tilde p_N(\theta) 
\end{bmatrix} \begin{bmatrix} c_0 \\ \vdots \\ c_N\end{bmatrix}. 
\end{align}
The vector of coefficients $c=[c_0,\ldots, c_N]^\top\in \mathbb R^{N+1}$ is referred to as the coordinate vector. 

\begin{definition}[Differentiation matrix]\label{def:D}
A matrix $\tilde D\in \mathbb R^{(N+1)\times (N+1)}$ is called a differentiation matrix for the basis $\{\tilde p_0(\theta),\ldots,\tilde p_N(\theta)\}$ if it maps by
\begin{align}
d=\tilde D c
\end{align} 
the coordinates $c\in \mathbb R^{N+1}$ of a polynomial $g(\theta)=\sum_{k=0}^N c_k \tilde p_k(\theta)$ in that basis  to the coordinates  of its derivative $g'(\theta)=\sum_{k=0}^N d_k \tilde p_k(\theta)$.
\end{definition}
 
The $k$-th column of the differentiation matrix  is built from the coordinates of the differentiated $k$-th basis polynomial  
\begin{align}\label{eq:diffpk}
\tilde p_k'(\theta)&=\begin{bmatrix} 
 \tilde p_0(\theta) & \cdots & \tilde p_N(\theta) 
\end{bmatrix} \begin{bmatrix} \tilde D_{0,k}\\ \vdots \\ \tilde D_{N,k} \end{bmatrix} 
\end{align}
since differentiating (\ref{eq:polysumbasis}) yields  
\begin{align}
g'(\theta)&=\begin{bmatrix} 
 \tilde p_0'(\theta) & \cdots & \tilde p_N'(\theta) 
\end{bmatrix} \begin{bmatrix} c_0 \\ \vdots \\ c_N\end{bmatrix}
\nonumber \\
&= \begin{bmatrix} 
 \tilde p_0(\theta) & \cdots & \tilde p_N(\theta) 
\end{bmatrix}  \underbrace{ \begin{bmatrix} \tilde D_{0,0} & & \tilde D_{0,N}\\  \vdots & \cdots & \vdots  \\ \tilde D_{N,0}  && \tilde D_{N,N}\end{bmatrix}}_{=:\tilde D}  \underbrace{\begin{bmatrix} c_0 \\ \vdots \\ c_N\end{bmatrix}}_{c}. 
\label{eq:Dc}
\end{align}

\begin{lemma}[Legendre differentiation matrix]
The differentiation matrix for Legendre basis polynomials $ \tilde p_k=p_{k} \colon [-1,1]\to \mathbb R$, $k\in \{0,\ldots, N\}$,  is $\tilde D=D_c$, 
\begin{align}
  D_{c}:= 
\left[
{\color{col} 
 \begin{smallmatrix}
0 & \bl 1 & 0 & \bl 1 & 0 & \bl 1 & \ldots & 0
\\ 
0 & 0 & \bl 3 & 0 & \bl 3 & 0 & \ldots & \bl 3
\\ 
0 & 0 & 0 & \bl 5 & 0 & \bl 5 & \ldots & 0
\\
0 & 0 & 0 & 0 & \bl 7 & 0 &  \ldots & \bl 7
\\ 
0 & 0 & 0 & 0 & 0 & \bl 9  & \ldots & 0
\\ 
0 & 0 & 0 & 0 & 0 & 0 &  \ldots & \bl{\!11\!}
\\[-0.5em]
  &   &   &   &   &   &     \ddots &  
\\[-0.5em]
 0 & 0 & 0 & 0 & 0 & 0 & \ldots & 0 
\end{smallmatrix} 
}
\right]  
\end{align} 
(the last column is shown for the case of $N$ being even, otherwise a last column $[1, 0, 5, 0, 9, \ldots, 0, (2N-1), 0]^\top$ is to be appended). \fine
\end{lemma}
Correspondingly, for the scaled and shifted basis polynomials $p_{k}(\vartheta(\theta))$ used in (\ref{eq:xtN}), the differentiation matrix becomes
\begin{align}\label{eq:scaledD}
\vartheta'(\theta)  D_c \stackrel{(\ref{eq:vartheta})}= \frac 2 \delay   D_c . 
\end{align}

\begin{remark}[Relation to the differentiation matrix in other spectral methods]
Note that the differentiation matrix is nilpotent since the $(N+1)$-th derivative of a polynomial of degree $N$ is zero, i.e. $\tilde D^{(N+1)}=0$. The differentiation matrix for any other polynomial basis is related to $D_c$ via a similarity transform reflecting the underlying change of basis. The Legendre differentiation matrix has the advantage to be rather sparse,  in contrast to the dense differentiation matrix for Lagrange basis polynomials, on which a  collocation method  relies, cf.\ \cite[Fig.~3.6]{Scholl.2024c}. 
\end{remark}

 \subsection{Legendre-tau discretization}
The Legendre-tau method can be interpreted as incorporating the projection  $\mathrm{Proj}_{\mathrm{cont}}^\N{N}$ from (\ref{eq:ProjCont}),  such that, in place of  the right-hand side $\mathscr A \left[\begin{smallmatrix}
 x_t(\cdot) \\ x_t(0) 
\end{smallmatrix}\right] + \mathscr B u(t)$ from (\ref{eq:abstractLTI}), only 
\begin{align*}
\mathscr A \underbrace{\mathrm{Proj}_{\mathrm{cont}}^\N{N}\left[\begin{smallmatrix}
 x_t(\cdot) \\ x_t(0) 
\end{smallmatrix}\right]}_{=:\left[\begin{smallmatrix}
 x_t^\N{N}(\cdot) \\ x_t^\N{N}(0)  
\end{smallmatrix}\right] }
  + \mathscr B u(t) 
\end{align*}
is to be considered. Thus, the differentiation w.r.t.\ $\theta$ from (\ref{eq:PDE}), or the first part of $\mathscr A$,  is only applied to a polynomial $ x_t^\N{N}(\theta)= \sum_{k=0}^N x_c^k(t) p_{k}(\vartheta(\theta))$,   represented by  
\begin{align}
\text{coordinates of $x_t^\N{N}$:} \qquad \begin{bmatrix} x_c^0(t) \\ \vdots \\ x_c^N(t) \end{bmatrix} \in \mathbb R^{n(N+1)}
.
\end{align}
Because of (\ref{eq:scaledD}), the derivative $(x_t^\N{N})'(\theta)=\mathrm d / \mathrm d \theta \; x_t^\N{N}(\theta)$  can be expressed in terms of $D_c$, combined with a Kronecker product with $I_n$ to get a block matrix that is compatible with the vector-valued components $x_c^k(t)\in \mathbb R^n$. Thus, the derivative is represented by  
\begin{align} \label{eq:DinA}
\text{coordinates of $(x_t^\N{N})'$:} \qquad 
(\frac 2 \delay D_c \otimes I_n) \begin{bmatrix} x_c^0 (t) \\ \vdots \\ x_c^N (t)\end{bmatrix}.
\end{align}
To incorporate the boundary condition (\ref{eq:BC}), or the second part of $\mathscr A$, formally the same strategy as in (\ref{eq:x0N}) is followed, which is again only a modification of the last  row: First, we compensate the existing sum of (\ref{eq:DinA}), which requires the negative of  the column sums of the differentiation matrix; then,   
we add the desired boundary value from (\ref{eq:BC}), which is 
\begin{align*}
&A_0  \underbrace{\phi^\N{N} (0)}_{\sum_{k=0}^N x_c^k} 
 + A_1 \underbrace{\phi^\N{N} (-\delay)}_{\sum_{k=0}^N (-1)^k  x_c^k} + Bu(t) =
\\
&\left(
A_0 \begin{bmatrix} I_n & \cdots & I_n\end{bmatrix} + A_1 \begin{bmatrix} I_n &  \cdots & (-1)^N I_n\end{bmatrix} 
\right)\begin{bmatrix} x_c^0 \\ \vdots \\ x_c^N \end{bmatrix}
\\*
&+B u(t). 
\end{align*} 
As a result, the matrices $A_{cc}$ and $B_c$ in Def.~\ref{def:Acc} below are obtained. They build the following finite-dimensional  system for the coordinate vector
\begin{subequations}\label{eq:LTILegendreTau}
\begin{align}
\dot x_c(t) &=
 A_{cc}  
x_c(t)
+
 B_c 
u(t) \label{eq:aLTILegendreTau}
\\ 
y(t)&=  C_c 
x_c(t). 
\end{align}
\end{subequations} 
\begin{definition}[Legendre-tau discretization\label{def:Acc}]
The  Legendre-tau system matrices $A_{cc}\in \mathbb R^{n(N+1)\times n(N+1)}$, $B_{c}\in \mathbb R^{n(N+1)\times m}$, and $C_c\in \mathbb R^{p\times n(N+1)}$ of (\ref{eq:LTI})  
are
\begin{align*}
A_{\mathrm{cc}}&=
\frac 2 \delay
  \left[
{\color{col} 
 \begin{smallmatrix}
0 & \bl 1 & 0 & \bl 1 & 0 & \bl 1  & \ldots & 0
\\ 
0 & 0 & \bl 3 & 0 & \bl 3 & 0  & \ldots & \bl 3
\\ 
0 & 0 & 0 & \bl 5 & 0 & \bl 5  & \ldots & 0
\\
0 & 0 & 0 & 0 & \bl 7 & 0  & \ldots & \bl 7
\\ 
0 & 0 & 0 & 0 & 0 & \bl 9  & \ldots & 0
\\ 
0 & 0 & 0 & 0 & 0 & 0 & \ldots & \bl{\!11\!}
\\[-0.3em]
  &   &   &   &   &   &   \raisebox{3pt}{\scalebox{0.5}[0.6]{ $   \ddots $}} &  \raisebox{5pt}{\scalebox{1}[0.5]{$\vdots$}}
\\[-0.5em]
 0 & \bl{\textrm{-}1} & \bl{\textrm{-}3} & \bl{\textrm{-}6} & \bl{\!\textrm{-}10} & \bl{\!\textrm{-}15}   & \ldots & \bl{\!\!\textrm{-}\frac{N(N+1)}{2}\!\!} 
\end{smallmatrix} 
}
\right]
\otimes I_n
\\*
&\quad +
 \left[
{\color{col}
\begin{smallmatrix}
0_{n\times n} & 0_{n\times n} &0_{n\times n} 
&\cdots 
&0_{n\times n} 
\\[-0.25em] 
\raisebox{5pt}{\scalebox{1}[0.75]{$\vdots$}}  & \raisebox{5pt}{\scalebox{1}[0.75]{$\vdots$}}  & \raisebox{5pt}{\scalebox{1}[0.75]{$\vdots$}}  & &\raisebox{5pt}{\scalebox{1}[0.75]{$\vdots$}}  &
\\[-0.25em] 
0_{n\times n} & 0_{n\times n} &0_{n\times n} 
&\cdots 
&0_{n\times n}
\\
\bl{(A_0+A_1)} & \bl{(A_0-A_1)} & \bl{(A_0+A_1)}
&\cdots
& \bl{(A_0+(-1)^N \!A_1)}
\\[0.25em]
\end{smallmatrix}}\right]
\\
B_c&= \begin{bmatrix}
0_{nN\times m} \\ B
\end{bmatrix}
\\
C_c &= 
\left[\begin{smallmatrix} 
\bl{(C_0+C_1)}\; & \;\bl{(C_0-C_1)}\; & \;\bl{(C_0+C_1)}\;
&\cdots
&\; \bl{(C_0+(-1)^N \!C_1)}
\end{smallmatrix} \right]. 
\end{align*}
\end{definition}

We have thus obtained the Legendre-tau discretization of the time-delay system. 
\subsection{Operator approximants}
A main advantage of the  time-domain discretization given in Def.~\ref{def:Acc} is that it comes with an explicit relation to the operators $(\mathscr A, \mathscr B, \mathscr C)$ from Def.~\ref{def:infiniteDimOperators}. In fact, the matrices $(A_{cc}, B_c,C_c)$ are coordinate representations of operators $(\mathscr A^\N{N}, \mathscr B^\N{N}, \mathscr C^\N{N})$, for which convergence properties towards $(\mathscr A, \mathscr B, \mathscr C)$ can be investigated.  

 If the right-hand side of (\ref{eq:aLTILegendreTau}) is conventionally interpreted as coefficient vector of Legendre basis polynomials and their endpoint (denoted by $\mathsf g_0,\ldots,\mathsf g_N$ below), then the modification of the last row of (\ref{eq:DinA}) mirrors the projection from Sec.~\ref{sec:initialdata}, and thus  $A_{cc}$ is a coordinate representation of $\mathrm{Proj}_{\mathrm{cont}} \mathscr A \mathrm{Proj}_{\mathrm{cont}}$. If, however, the last coordinate is interpreted as coefficient of a zero function and a discontinuous endpoint (denoted by $\mathsf h_N$ below), then $A_{cc}$ even becomes a coordinate representation of  $\mathscr A \mathrm{Proj}_{\mathrm{cont}}^\N{N}$. 
The latter perspective is chosen in the following proposition. To simplify the notation, we consider   only the scalar case $n=1$.
\begin{proposition} [Representations of operators {\cite{Scholl.2025}}\label{prop:LegendreTauOperators}]
Assume $n=1$. 
Let, for $\mathsf a,\mathsf b,\mathsf c\in M_2$, the dyadic product in $M_2$ be denoted by $(\mathsf a\otimes \mathsf b) \mathsf c= \mathsf a \langle \mathsf b, \mathsf c\rangle_{M_2}$. Moreover, given a basis $\{ \mathsf h_0, \ldots, \mathsf h_N\}\subset V_{\mathsf h}^\N{N}\subset M_2$, the dual basis functions are denoted by  $\underline {\mathsf h}^k \in V_{\mathsf h}^\N{N}$, i.e., they satisfy $\forall j,k\in \{0,\ldots,N\}: \langle \mathsf h_j, \underline{\mathsf h}^k \rangle_{M_2}=\delta_j^k$. 
Let $\mathsf e_j$ be the $j$-th canonical unit vector of $\mathbb R^m$ or $\mathbb R^p$, let   
\begin{align*}
&\mathsf g_0= \begin{bmatrix} p_{0}(\vartheta(\cdot)) \\ 1 \end{bmatrix}, \quad \ldots, \quad \mathsf g_{N}= \begin{bmatrix} p_{N}(\vartheta(\cdot)) \\ 1 \end{bmatrix}, 
\end{align*}
be the Legendre basis pairs in $M_2$, and define 
\begin{align*}
&\mathsf h_0= \mathsf g_0, \quad \ldots,\quad  \mathsf h_{N-1}= \mathsf g_{N-1}, \quad \mathsf h_{N}= \begin{bmatrix} 0_{[-\delay,0]} \\ 1 \end{bmatrix}.  
\end{align*} 
Then $\mathrm{Proj}_{\mathrm{cont}}^\N{N}=  \sum\limits_{m=0}^N  {\mathsf g_{m}}\otimes \underline{\mathsf h}^m=\sum\limits_{l=0}^N \sum\limits_{m=0}^N \delta^l_{\;m}\,{\mathsf g_{l}}\otimes \underline{\mathsf h}^m$, and the matrices in Def.~\ref{def:Acc} are coordinate representations of 
\begin{align}
\mathscr A^{\N{N}} :=\mathscr A \, \mathrm{Proj}_\mathrm{cont}^\N{N} 
&=
\sum_{j=0}^N \sum_{k=0}^N  (A_{\mathrm{cc}}) ^j_{\; k} \;\mathsf h_j \otimes \underline{\mathsf h}^k
\\
\mathscr B 
&=
\sum_{j=0}^N \sum_{k=1}^{m}  (B_{ c}) ^j_{\; k} \;\mathsf h_j \otimes \underline{\mathsf e}^k  
\\[1em]
\mathscr C^{\N{N}}:=\mathscr C \, \mathrm{Proj}_\mathrm{cont}^\N{N} 
&=
\sum_{j=1}^{p} \sum_{k=0}^N  (C_{ c})^j_{\; k} \;\mathsf e_j \otimes \underline{\mathsf h}^k,  
\end{align}
where $M^j_{\; k}$ denotes the $(j,k)$-th entry of a matrix $M$. 
\fine
\end{proposition}
As a consequence, the Legendre-tau-based approach can be used to obtain finite-dimensional approximations of operator equations built from $\mathscr A, \mathscr B, \mathscr C$. Due to the above relations, these boil down to matrix equations  with $A_{cc}, B_c,C_c$ that can be tackled numerically. For the application mentioned in the introduction, the equations of interest are algebraic Riccati equations. By KYP-lemma-based considerations, the criterion for the existence of a solution of the matrix equation can be related to the transfer function of the Legendre-tau discretization 
\begin{align} \label{eq:GLegendreTau}
G_{\mathcal L}^\N{N}(s)=C_c(sI_{n(N+1)}-A_{cc})^{-1}B_c. 
\end{align}

\section{Main result: Transfer function equivalence}\label{sec:mainresult}

Having  motivated  the Padé-based approximation $G_{\mathcal P}^\N{N}(s)$ in Sec.~\ref{sec:PadeBasedGN} and the Legendre-tau discretization with its transfer function $G_{\mathcal L}^\N{N}(s)$ in Sec.~\ref{sec:LegendreTau}, we can state the main result of this article.  

\begin{theorem}[Main result\label{thm:mainresult}]
The Legendre-tau matrices $(A_{cc},B_c,C_c)$ from Def.~\ref{def:Acc} are a state-space realization of the Padé-based transfer function approximation  $G_{\mathcal P}^\N{N}(s)$ from Def.~\ref{def:PadeBased}, i.e., 
\begin{align}
G_{\mathcal L}^\N{N}(s)=G_{\mathcal P}^\N{N}(s), 
\end{align}
with $G_{\mathcal L}^\N{N}(s)$ defined in (\ref{eq:GLegendreTau}).
\fine \end{theorem}
The proof is given in Sec.~\ref{sec:proof} below. 

\subsection{A partial coordinate transformation}\label{sec:coordTrafo}
To simplify the proof, we first introduce coordinates $x_b$ that are related to $x_c$ via a regular transformation matrix  
\begin{align}
x_c&= T_{cb} x_b.      
\end{align}
The LTI system (\ref{eq:LTILegendreTau}) is rewritten as
\begin{subequations}\label{eq:LTILegendreTauTcb}
\begin{align}
T_{cb} \dot x_b(t) &=
 A_{cb}  
x_b(t)
+
 B_c 
u(t)
\\* 
y(t)&=  C_b 
x_b(t). 
\end{align}
\end{subequations}  
Choosing
\begin{subequations}\label{eq:TcbAcbBcCb}
\begin{align}
T_{cb}&:=
\left[\begin{smallmatrix} 
\\[+0.4em]
1 \;& \,0\, & -1  
\\
& 1 \;& \,0\, & -1  
\\[-0.75em]
&& 1 &  & \ddots
\\[-0.5em]
&&& \ddots  &    & \!-1\\[+0.25em]
&&&&   & 0 \\[-0.75em]
&&&&& 1 \vphantom{\ddots} \\[+0.5em]
\end{smallmatrix} \right]
\otimes I_n,
\\
A_{cb}&= A_{cc} T_{cb}
\\
&= \frac 2 \delay
  \left[
{\color{col} 
 \begin{smallmatrix}
0 & \bl 1 & 0 & 0 & 0 & 0 & \ldots & 0
\\ 
0 & 0 & \bl 3 & 0 & 0 & 0  & \ldots & 0
\\ 
0 & 0 & 0 & \bl 5 & 0 & 0  & \ldots & 0
\\
0 & 0 & 0 & 0 & \bl 7 & 0  & \ldots & 0
\\ 
0 & 0 & 0 & 0 & 0 & \bl 9  & \ldots & 0
\\ 
0 & 0 & 0 & 0 & 0 & 0 & \ldots &  0
\\[-0.3em]
  &   &   &   &   &   &   \raisebox{3pt}{\scalebox{0.5}[0.6]{ $   \ddots $}} &  \raisebox{5pt}{\scalebox{1}[0.5]{$\vdots$}}
\\[-0.5em]
 0 & \bl{\textrm{-}1} & \bl{\textrm{-}3} & \bl{\textrm{-}5} & \bl{\!\textrm{-}7} & \bl{\!\textrm{-}9}   & \ldots & \bl{\!\!\textrm{-}(2N-1)\!\!} 
\end{smallmatrix} 
}
\right]
\otimes I_n
\nonumber\\*
&\quad +
 \left[
{\color{col}
\begin{smallmatrix}
0_{n\times n} & 0_{n\times n} &0_{n\times n} 
&\cdots 
&0_{n\times n} 
\\[-0.25em] 
\raisebox{5pt}{\scalebox{1}[0.75]{$\vdots$}}  & \raisebox{5pt}{\scalebox{1}[0.75]{$\vdots$}}  & \raisebox{5pt}{\scalebox{1}[0.75]{$\vdots$}}  & &\raisebox{5pt}{\scalebox{1}[0.75]{$\vdots$}}  &
\\[-0.25em] 
0_{n\times n} & 0_{n\times n} &0_{n\times n} 
&\cdots 
&0_{n\times n}
\\
\bl{A_0+A_1} & \bl{A_0-A_1} & 0_{n\times n}
&\cdots
& 0_{n\times n}
\\[0.25em]
\end{smallmatrix}}\right], \nonumber
\\
B_c&= \begin{bmatrix}
0_{nN\times m} \\ B
\end{bmatrix},
\\
C_b &=C_c T_{cb}
\\
&=\begin{bmatrix} 
\bl{C_0+C_1} & \bl{C_0-C_1} & 0_{p\times n}
&\cdots
&0_{p\times n}
\end{bmatrix}, \nonumber
\end{align}
\end{subequations}
the matrices $A_{cb}$ and $C_b$ on the right-hand side of (\ref{eq:LTILegendreTauTcb}) gain sparsity compared to $A_{cc}$ and $C_c$ in (\ref{eq:LTILegendreTau}). We do not multiply by $T_{cb}^{-1}$ but keep the descriptor form (a partial coordinate transformation) in order to preserve the sparsity and the special role of the last row.
We summarize the intermediate step as follows.
\begin{lemma}
 The Legendre-tau transfer function $G_{\mathcal L}^\N{N}(s)$ from (\ref{eq:GLegendreTau}) can equivalently be defined via
\begin{subequations}\label{eq:GLegendreTauTcb}
\begin{align}
(sT_{cb}-A_{cb}) R_b(s) &= B_c \label{eq:aGLegendreTauTcb}
\\
G_{\mathcal L}^\N{N}(s) &= C_{b} R_b(s), \label{eq:bGLegendreTauTcb} 
\end{align}
\end{subequations}
where $T_{cb}, A_{cb},B_c$, and $C_b$ are given by (\ref{eq:TcbAcbBcCb}). 
\fine
\end{lemma}

\subsection{Relation to Bessel polynomials}\label{sec:Bessel}
The standard representation of the $[N/N]$ Padé approximation of the exponential function relies on 
\begin{align}
\upsilon_N(z) \label{eq:UpsilonFracFrac}
&\stackrel{(\ref{eq:AllpassPadeDef})}= \sum_{k=0}^N \frac{\tfrac 1 {k!}\tfrac {N!}{ (N-k)!}}{ \hspace{0.5em} \tfrac {(2N)!}{(N+(N-k))!}\hspace{0.5em} }
z^k. 
\end{align}
The latter, however, is closely related to the $N$-th reverse Bessel polynomial 
\begin{align}
\theta_N(z)
&\stackrel{\mathrm{def}}=
\sum_{j=0}^N {\tfrac 1 {j!}\tfrac {(N+j)!}{ (N-j)!}}\frac {z^{N-j}} {2^j} 
\end{align}
and the $N$-th Bessel polynomial  (related by $\theta_N(z)=z^Nb_N(\tfrac 1 z)$) 
\begin{align}
b_N(z)
&\stackrel{\mathrm{def}}=\sum_{j=0}^N {\tfrac 1 {j!}\tfrac {(N+j)!}{ (N-j)!}}\big({\tfrac z 2 }\big)^j, 
\end{align}
 respectively, cf.~\cite[eq.~(2.8)]{Bruin.1981}. 
\begin{lemma}[Relation to Bessel polynomials] 
\begin{align*}
&\upsilon_N(z)
=\frac {N!}{(2N)!} 2^N\, \theta_N(\tfrac 1 2 z) = \frac {N!}{(2N)!} 2^N\,  (\tfrac 1 2 z)^N
b_N((\tfrac 1 2 z)^{-1}). 
\end{align*}
\fine
\end{lemma} 
\begin{proof} Substituting $k=N-j$ in (\ref{eq:UpsilonFracFrac}). 
\end{proof}
 Consequently, the following equivalent representations for the Padé approximant (\ref{eq:AllpassPadeDef}) are obtained. 
\begin{lemma}[{All-pass Padé approximant in terms of Bessel polynomials\label{lem:Bessel}}]  
\begin{align*}
\mathcal P_{[N/N]}\mathrm {exp} (-\delay s) 
&=
\frac {\upsilon_N(-\delay s)}{\upsilon_N(\delay s)} 
 =\frac{\theta_N(-\tfrac \delay 2 s)}{\theta_N(\tfrac \delay 2 s)} 
\\
& = (-1)^N \frac{  b_N(-(\tfrac \delay 2 s)^{-1})}{ b_N((\tfrac \delay 2 s)^{-1})}, \qquad s\neq 0 .
\end{align*}\fine
\end{lemma}
\begin{example}
If $N=4$, then 
\begin{align*}
&\upsilon_4(-\delay s) = 1-\tfrac 1 2 \delay s + \tfrac 3 {28} (\delay  s)^2-\tfrac 1 {84} (\delay  s)^3 + \tfrac 1 {1680} (\delay  s)^4
\\
 &\theta_4(-\tfrac \delay 2 s) 
 =
(\tfrac \delay 2 s)^4-10 (\tfrac \delay 2 s) ^3+45 (\tfrac \delay 2s)^2-105  \tfrac \delay 2  s + 105,
\end{align*}
and
\begin{align*}
&b_4(-(\tfrac \delay 2 s)^{-1})
\\*
&=
105 (\tfrac \delay 2 s)^{-4}-105 (\tfrac \delay 2 s)^{-3}+ 45 (\tfrac \delay 2 s)^{-2} - 10 (\tfrac \delay 2 s)^{-1}
+1
\nonumber \\
&=
1680 \tfrac{1}{\delay^4 s^4}-840 \tfrac{1}{\delay^3 s^3}+ 180 \tfrac{1}{\delay^2 s^2} - 20 \tfrac{1}{\delay  s }
+1
\end{align*}
to be compared with (\ref{eq:padeexample}). 
\fine
\end{example}
Based on Lemma~\ref{lem:Bessel},  we rewrite $G_{\mathcal P}^\N{N}(s)$. 
\begin{lemma}[Padé-based approximation of $G$  in terms of Bessel polynomials \label{lem:PadeGNBessel}]
The Padé-based approximation of $G$ from Def.~\ref{def:PadeBased} equals  
\begin{align*}
G_{\mathcal P}^\N{N}(s)
&=
\Big(C_0  b_N((\tfrac \delay 2 s)^{-1}) +  (-1)^N C_1    b_N(-(\tfrac \delay 2 s)^{-1}) \Big ) 
\\
&\qquad 
\Big(s  b_N((\tfrac \delay 2 s)^{-1})   I_n - A_0  b_N((\tfrac \delay 2 s)^{-1}) \\
&\qquad \hspace{2cm}  - (-1)^N A_1   b_N(-(\tfrac \delay 2 s)^{-1}) 
\Big)^{-1} B , 
\end{align*}
for $s\neq 0$ and wherever the involved inverse exists. 
\fine
\end{lemma}

\subsection{Proof of equivalence}\label{sec:proof}
Based on the intermediate steps from Sec.~\ref{sec:coordTrafo} and Sec.~\ref{sec:Bessel},  Thm.~\ref{thm:mainresult} is proven as follows. 
\begin{proof} If $N=0$, the equivalence follows from $A_{cc}=A_0+A_1$, $B_c=B$, $C_c=C_0+C_1$ in (\ref{eq:GLegendreTau}) and $\mathcal P_{[0/0]}\mathrm{exp}(-s\delay)=1$ in Def.~\ref{def:PadeBased}. Consider $N\geq 1$.  
We introduce for $z, 3z, 5z,   \ldots$ the abbreviation 
\begin{align}
\beta_j(z):=(2j+1)z, \qquad j\in\{0,\ldots, N-1\},
\end{align}
 to rewrite (\ref{eq:aGLegendreTauTcb}) as
\begin{align}
& \left(s \left[\begin{smallmatrix}
1 & -\beta_0(\tfrac 1 s \tfrac 2 \delay) & -1 
\\ 
& 1 & -\beta_1(\tfrac 1 s \tfrac 2 \delay) & -1
\\
&& 1 & \ddots & \ddots 
\\
&&&&&-1
\\
&&&&1 &  -\beta_{N-1}(\tfrac 1 s \tfrac 2 \delay)
\\
0 & \beta_0(\tfrac 1 s \tfrac 2 \delay) & \beta_1(\tfrac 1 s \tfrac 2 \delay) 
&&& (1+\beta_{N-1}(\tfrac 1 s \tfrac 2 \delay))
\end{smallmatrix}\right]\right. 
\otimes I_{n}
\nonumber \\*
& \hspace{1cm}
- \left.\left[\begin{smallmatrix}
0 & 0  & 0 & 0  &  \cdots &0  & 0
\\
\vdots & \vdots & \vdots & \vdots &&\vdots & \vdots
\\
0&  0 &  0 & 0 &          &  0& 0
\\
A_0+A_1& A_0-A_1 &  0& 0& \cdots      &   0  & 0
\end{smallmatrix}\right]\right)
 \left[\begin{smallmatrix} R_b^0(s) \\ \vdots \\R_b^{N}(s) \end{smallmatrix}\right]
=
\left[\begin{smallmatrix}
0 
\\
\vdots
\\ 
0 
\\ 
B
\end{smallmatrix}\right].
\label{eq:Rb_system}
\end{align}
As a first step, we omit the last (block) row of the system of equations (\ref{eq:Rb_system}). For  $N\geq 2$, it follows from  Lemma~\ref{lem:besselPoly_r1r2} in the Appendix that 
\begin{align} 
\label{eq:R0plusR1}
 R_b^0 (s) +  R_b^1(s) &= b_N(\tfrac 1 s \tfrac 2 \delay)  R_b^N(s)
\\*
 R_b^0(s) -  R_b^1(s) &=  (-1)^N   b_N(-\tfrac 1 s \tfrac 2 \delay)   R_b^N(s),   
\label{eq:R0minusR1}
\end{align}
which thus provides the link to Bessel polynomials.
 By direct calculation, (\ref{eq:R0plusR1}) and (\ref{eq:R0minusR1}) can also be shown for $N=1$ with $b_1(z)=z+1$. 
As a second step, we add all (block) rows of (\ref{eq:Rb_system}), 
 \begin{align*}
s \underbrace{(  R_b^0+  R_b^1)}_{ (\ref{eq:R0plusR1})} -  A_0 \underbrace{( R_b^0+ R_b^1)}_{(\ref{eq:R0plusR1})} 
-  A_1 \underbrace{(  R_b^0-  R_b^1)}_{(\ref{eq:R0minusR1})}  &= B.
\end{align*}
Based on the latter, the unknown $ R_b^N(s)$ from the right-hand side of  (\ref{eq:R0plusR1}) and (\ref{eq:R0minusR1}) can be determined as
\begin{align}
&  R_b^N(s)\\
&=  \Big( b_N(\tfrac 1 s \tfrac 2 \delay)  s I_n  -  b_N(\tfrac 1 s \tfrac 2 \delay)  A_0 
-    (-1)^N b_N(-\tfrac 1 s \tfrac 2 \delay)  A_1  \Big)  ^{-1} B .
\nonumber 
\end{align}
The result in turn yields  in (\ref{eq:bGLegendreTauTcb})  that
\begin{align} \label{eq:G_from_Rb_res}
G_{\mathcal L}^\N{N}(s)
	&=
	C_0 \underbrace{\big(R_b^0+R_b^1\big)}_{ (\ref{eq:R0plusR1})}
	+
  C_1 \underbrace{\big(R_b^0-R_b^1\big)}_{(\ref{eq:R0minusR1})}
\nonumber \\
&=
\Big( C_0 b_N(\tfrac 1 s \tfrac 2 \delay) + (-1)^N C_1  b_N(-\tfrac 1 s \tfrac 2 \delay)
\Big) R_b^N(s), 
\end{align}
which completes the proof  by Lemma~\ref{lem:PadeGNBessel} for $s\neq 0$  wherever the involved inverse exists. Since $G_{\mathcal L}^\N{N}$  and $G_{\mathcal P}^\N{N}$ are rational matrix functions that coincide on an open subset of $\mathbb C$, they coincide wherever both are defined (in particular,  the equality extends to $s=0$ if  $s=0$ is not a pole).
\end{proof}

\subsection{An alternative perspective} 

The Legendre-tau method can be viewed as a particular instance of Lanczos' tau method  \cite{Lanczos.1938}. In its original form, this method relies on a parameter $\tau$, which gave the tau method its name.  Originally, Lanczos' tau method was proposed for ODEs rather than distributed systems \cite{Lanczos.1938}. 

 Notably, there is a known relation between  type $[M/N]$ Padé approximants of the exponential function and Lanczos' tau method applied to the ODE $y'(x)=y(x)$ \cite{Baker.1996}. That is why, in Appendix~\ref{sec:linkToExpODE}, we take a closer look at this perspective. We apply Lanczos' tau method to the ODE that arises if $G(s)$ is defined via the abstract LTI system $(\mathscr A, \mathscr B, \mathscr C)$ from Def.~\ref{def:infiniteDimOperators}. Though less self-contained than the above proof, this known intermediate result offers a generalization of Thm.~\ref{thm:mainresult} in Thm.~\ref{thm:equivalenceFromLanczosTau}: Also  non-all-pass  $[M/N]$ Padé approximants with  $M\geq N$ can be obtained if the basis polynomials (and hence the differentiation matrix) are adapted  accordingly.

\section{Application}\label{sec:application}
Finally, we consider an application for which the proven equivalence is particularly useful. 

Assume $\mathscr A, \mathscr B,\mathscr C$ are defined as in Def.~\ref{def:infiniteDimOperators} and $\mathscr C$ has the decoupled structure 
  \begin{align*}
\mathscr C   \begin{bmatrix} \phi \\ r \end{bmatrix}   
 =
 \begin{bmatrix}  \tilde C_1 \phi(-\delay)  \\ \tilde C_0  r  \end{bmatrix},  
\end{align*}
where $\tilde C_0\in  \mathbb R^{p_0\times n}$, $\tilde C_1\in \mathbb R^{p_1\times n}$, $p_0+p_1=p$. The  infinite-dimensional algebraic Riccati equation
\begin{align*} 
&\Big\langle \mathscr P  \mathscr A 
\mathsf x 
,
\mathsf x 
\Big\rangle_{M_2}
+
\Big\langle   \mathscr P  \mathsf x ,  \mathscr A  \mathsf x \Big\rangle_{M_2}
\\
&=
-{\gamma}^2  
\Big\langle   \mathscr C  \mathsf x ,  \mathscr C \mathsf x  \Big \rangle_{\mathbb R^{p}}  
-
\Big\langle 
  \mathscr B^* \mathscr P  \mathsf x ,    \mathscr B ^* \mathscr P 
\mathsf x 
\Big\rangle_{\mathbb R^m},
\end{align*}
$\forall\mathsf x \in D(\mathscr A) $, becomes relevant for a Lyapunov-based small-gain result \cite{Scholl.2026}. Given $\mathscr A$ generates an exponentially stable  $C_0$-semigroup, the equation 
can be shown to admit a real self-adjoint solution  $\mathscr P\colon M_2\to M_2$ if 
\begin{align}
\gamma< \gamma_{\max}:=1/ \|G\|_{H_\infty}, 
\end{align}
\cite{Scholl.2026}.
A numerical approximation of $\mathscr P$ is  of interest to make sublevel sets of the resulting quadratic form  evaluable or to compute accurate bounds   on $\mathscr P$. To this end, we use the Legendre-tau-based approximation 
\begin{align*} 
&\Big\langle \mathscr P^\N{N}  \mathscr A^\N{N} 
\mathsf x 
,
\mathsf x 
\Big\rangle_{M_2}
+
\Big\langle   \mathscr P^\N{N}  \mathsf x ,  \mathscr A^\N{N}   \mathsf x \Big\rangle_{M_2}
\\*
&=
-{\gamma}^2  
\Big\langle   \mathscr C^\N{N}  \mathsf x ,  \mathscr C^\N{N}  \mathsf x  \Big \rangle_{\mathbb R^{p}}  
-
\Big\langle 
  \mathscr B^* \mathscr P^\N{N}  \mathsf x ,    \mathscr B ^* \mathscr P^\N{N} 
\mathsf x 
\Big\rangle_{\mathbb R^m},  
\end{align*} 
\cite{Scholl.2024b}. Due to Proposition~\ref{prop:LegendreTauOperators}, the latter reduces to a matrix-valued algebraic Riccati equation with $(A_{cc},B_c,C_c)$, and an unknown matrix $P_c$  as coordinate representation of the unknown $\mathscr P^\N{N}$, see \cite[Sec.~A.3.3]{Scholl.2024c}. If $A_{cc}$ is Hurwitz (which, under the stability assumption, is true by \cite[Thm.~5.3]{Ito.1985} if $N$ is sufficiently large), the thus obtained matrix equation has a real-valued symmetric solution if 
\begin{align}
\gamma< \gamma_{\max}^\N{N}:=1/ \|G_{\mathcal L}^\N{N}  \|_{H_\infty}.  
\end{align}
When examining convergence properties of $\mathscr P^\N{N}$, it is important that this solution exists whenever $\mathscr P$ exists provided $N$ is sufficiently large. The present article states that $G_{\mathcal L}^\N{N}$ coincides with the Padé-based transfer function $G_{\mathcal P}^\N{N}$, and thus makes results that are known from $G_{\mathcal P}^\N{N}$ applicable.  
\begin{theorem}[Convergence of the $H_\infty$-norm]
 Assume that $\mathscr A$ generates an exponentially stable semigroup.   Then the $H_\infty$-norm of the Legendre-tau transfer function converges to the $H_\infty$-norm of the time-delay system transfer function, i.e., $\|G_{\mathcal L}^\N{N} \|_{H_\infty} \to \|G\|_{H_\infty}$ as $N\to \infty$. 
\fine
\end{theorem}
\begin{proof}
Due to the stability assumption, $G\in H_\infty$. Moreover, by \cite[Thm.~5.3]{Ito.1985}, $A_{cc}$ is Hurwitz if $N$ is sufficiently large, and thus $G_{\mathcal L}^\N{N}\in H_\infty$. Thus, by Thm.~\ref{thm:mainresult}, also $G_{\mathcal P}^\N{N}\in H_\infty$. For its frequency response,  uniform convergence is known from Lem.~\ref{lem:uniformConv}. By  the reverse triangle inequality, this implies convergence of the $H_\infty$-norm  
\begin{align}
\big\vert \|G_{\mathcal P}^\N{N} \|_{H_\infty}- \|G\|_{H_\infty} \big \vert \leq \|G_{\mathcal P}^\N{N} - G \|_{H_\infty} \stackrel{\text{Lem.}~\ref{lem:uniformConv}}\to 0,
\end{align}
as $N\to \infty$. Hence, due to the equivalence from Thm.~\ref{thm:mainresult},   $\big\vert \|G_{\mathcal L}^\N{N} \|_{H_\infty}- \|G\|_{H_\infty} \big\vert \to 0$ . 
\end{proof} 
As a consequence, in the above application $\gamma_{\max}^\N{N}\to \gamma_{\max}$ as $N\to \infty$. 

\begin{figure}
		\centering
 
			\begin{tikzpicture}[]
	\begin{scope} 
	\path[clip] (0,0) rectangle (5,3);
	
	\begin{scope}[yshift=0cm]
	\node[inner sep=0pt,anchor=south west] (fig_pdf) 
	at (0,0) 
	{\includegraphics[]{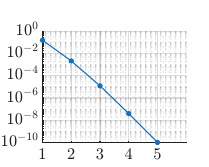}};
	\end{scope}
	\end{scope}	
 \node[anchor=north] at (3,0.2) {$N$};
 \node[anchor=east] at (-0,2) {$\Big\vert \|G_{\mathcal L}^\N{N}\|_{H_\infty}-\|G\|_{H_\infty}\Big\vert$};

	\end{tikzpicture}
	\caption{Convergence of the $H_\infty$-norm of the transfer function from the Legendre-tau discretization in Example~\ref{ex:Hinf}.	}
	\label{fig:Hinfty}
	
	\end{figure}

\begin{example}\label{ex:Hinf}
Consider 
\begin{align*} 
\dot x(t) &= \underbrace{\begin{bmatrix} 0&1\\-1&-2\end{bmatrix}}_{A_0} x(t) + \underbrace{\begin{bmatrix}0& 0\\ -1& 1\end{bmatrix}}_{A_1} x(t-1)
+ \underbrace{\begin{bmatrix} 0 \\ 1 \end{bmatrix}}_{B} u (t)
\\*
y(t) &= \underbrace{ \begin{bmatrix} 0 & 0 \\ 0 & 0 \\ 1 & 0 \\ 0 & 1 \end{bmatrix} }_{C_0=\left[\begin{smallmatrix} 0 \\ \tilde C_0\end{smallmatrix}\right]} x(t) +\underbrace{\begin{bmatrix} 1 & 0 \\ 0 & 1 \\ 0 & 0 \\ 0 & 0 \end{bmatrix}}_{C_1=\left[\begin{smallmatrix} \tilde C_1 \\ 0\end{smallmatrix}\right]}
x(t-1)   
\end{align*}
from \cite[Example~8.1]{Scholl.2026}. 
Fig.~\ref{fig:Hinfty} shows the observed rapid  convergence of $\|G_{\mathcal L}^\N{N}\|_{H_\infty}$ towards $\|G\|_{H_\infty}\approx 4.0625$ (the obtained value of $\|G\|_{H_\infty}$ is confirmed by computations via \cite{Appeltans.2022} and can also be plausibilized by considering singular values of $G(\mathrm i \omega)$ over different frequencies). \fine 
\end{example}

\section{Conclusion}\label{sec:Conclusion}
For LTI systems with a discrete delay in the state equation that may admit the same delay in the output equation, this article has shown that the transfer function from the Legendre-tau discretization coincides with the standard Padé-based approximation obtained by replacing the exponential terms by their all-pass Padé approximants. 
 
From the perspective of the Legendre-tau method, the result  makes convergence statements that are known for the Padé-based approximation applicable. These are particularly relevant if $(\mathscr A,\mathscr B,\mathscr C)$ in operator-valued algebraic Riccati equations are to be tackled numerically via their Legendre-tau-based approximations, and frequency-domain solvability criteria are to be evaluated. 

 From the perspective of a Padé approximation, the result offers a state-space realization that is simple to implement.  The  partial coordinate transformation appears to yield a particularly interesting form for numerical implementations. In particular, in contrast to generic state-space realizations, the Legendre-tau discretization provides an explicit interpretation of the finite-dimensional initial state in terms of the time-delay system initial function.

\appendix

\section{An equation system for the $N$-th Bessel polynomial} \label{sec:lemmaBesselPoly}

We use the recurrence relation for Bessel polynomials \cite{Krall.1949} 
\begin{subequations}
\begin{alignat}{4}
b_0(z)&\equiv 1,
\\
b_1(z)&=
z+1,
\\ 
b_{N+1}(z) &= \underbrace{(2N+1) z}_{=:\beta_N(z)} b_N(z) + b_{N-1}(z)  
\label{eq:BesselPoly_Recurrence}
\end{alignat}
\end{subequations}
to derive a relation between Bessel polynomials and a system of equations that occurs in the proof of Thm.~\ref{thm:mainresult}. 

\begin{lemma}\label{lem:besselPoly_r1r2}
Assume $N\geq 2$. Let $\beta_j(z)=(2j+1) z$, $j\geq 0$, and let $r_N(z)=[r_{N,0}(z), \ldots, r_{N,(N-1)}(z)]^\top$ solve the system of linear equations
\begin{align} \label{eq:linEq_rN}
\underbrace{\begin{bmatrix}
1 & -\beta_0(z) & -1 
\\
& \ddots & \ddots & -1 
\\
& & & -\beta_{N-2}(z) \\
&&& 1
\end{bmatrix}}_{M_N(z)\in \mathbb C^{N\times N}}
r_N(z)
=
\begin{bmatrix}
0 
\\
\vdots
\\ 
1 \\
\beta_{N-1}(z)
\end{bmatrix}, 
\end{align}
where, in the  case of $N=2$,  $M_2(z)=
\left[\begin{smallmatrix}
1&-\beta_0(z)\\
0&1
\end{smallmatrix}\right]$.   
Then the $N$-th Bessel polynomial $b_N(z)$ and $ (-1)^N b_N(-z)$ are  
\begin{align} \label{eq:bN_from_rN0_rN1}
b_N(z) &= r_{N,0}(z) + r_{N,1}(z), 
\\ 
 (-1)^N b_N(-z)  &=  r_{N,0}(z) - r_{N,1}(z) , 
\label{eq:bNminus_from_rN0_rN1}
\end{align}
using the first two components of $r_N(z)$ from (\ref{eq:linEq_rN}).  \fine
\end{lemma}

\begin{proof} 
Let $N\geq 3$. Consider the sequence of systems 
\begin{align*}
\underbrace{\begin{bmatrix}
1 & -\beta_0 & -1 &&\\
&\ddots & \ddots & \ddots & \\
&& 1 & \!-\beta_{N-2}\!  & -1 \\
&&& 1& \!-\beta_{N-1}\!  \\
&&&&1
\end{bmatrix}}_{M_{N+1}}
r_{N+1}
&=
\begin{bmatrix} 0 \\ \vdots \\ 0 \\ 1 \\ \beta_N \end{bmatrix}, 
\\[1em]
 \underbrace{ M_{N+1} \begin{bmatrix}  \\[-0.25em]  r_N \\[-0.25em] \\ 0 \end{bmatrix}}_{  \begin{bmatrix} M_N r_N \\ 0 \end{bmatrix}}
=
\begin{bmatrix} 0 \\ \vdots \\ 0 \\ 0 \\ 1 \\ \beta_{N-1} \\ 0 \end{bmatrix}, \quad 
\underbrace{  M_{N+1} \begin{bmatrix} \\[-0.75em]  r_{N-1}  \\[-1em] \\ 0 \\ 0  \end{bmatrix}}_{ \begin{bmatrix} M_{N-1} r_{N-1} \\ 0 \\ 0 \end{bmatrix}}
&=
\begin{bmatrix} 0 \\ \vdots \\ 0 \\ 1 \\ \beta_{N-2} \\ 0 \\ 0 \end{bmatrix}
\end{align*}
(throughout the proof, we suppress the dependence on $z$
whenever no confusion can arise).
As a first step, we show that the involved unknowns satisfy the recurrence 
\begin{align} \label{eq:r_rec}
r_{N+1} - \beta_N \begin{bmatrix} \\[-0.25em]  r_N \\[-0.25em] \\ 0 \end{bmatrix} -
\begin{bmatrix}  \\[-0.75em]  r_{N-1}  \\[-1em] \\ 0 \\ 0 \end{bmatrix} = \begin{bmatrix}  \\[-0.75em]  0_{(N-1)\times 1}  \\[-1em] \\ 1 \\ \beta_N \end{bmatrix}. 
\end{align} 
Indeed, multiplying both sides by the invertible matrix $M_{N+1}$    yields for the left-hand side
\begin{align*}
M_{N+1}\left(
r_{N+1} - \beta_N\! \begin{bmatrix} \\[-0.25em]  \!r_N\! \\[-0.25em] \\ 0 \end{bmatrix} -
\begin{bmatrix}  \\[-0.75em]  \!r_{N-1} \! \\[-1em] \\ 0 \\ 0 \end{bmatrix}
\right)
=
\begin{bmatrix} 0 \\ \vdots \\ 0 \\ -1 \\\!-\beta_N-\beta_{N-2}\! \\ \!1 -\beta_N \beta_{N-1} \!\\ \beta_N \end{bmatrix} 
\end{align*}
and for the right-hand side of (\ref{eq:r_rec}) 
\begin{align*}
M_{N+1}\!\! \begin{bmatrix} 0 \\ \vdots \\ 0 \\ 1 \\ 0 \end{bmatrix}
+ \beta_N M_{N+1\!}\! \begin{bmatrix} 0 \\ \vdots \\ 0 \\ 0 \\ 1 \end{bmatrix}
=
\begin{bmatrix} 0 \\ \vdots \\ 0 \\ -1 \\ \!-\beta_{N-2}\! \\ 1 \\ 0 \end{bmatrix}
+ 
\beta_N  \!
\begin{bmatrix} 0 \\ \vdots \\ 0 \\ 0 \\ -1 \\ \!-\beta_{N-1}\! \\ 1 \end{bmatrix}. 
\end{align*}
In particular, the resulting relation (\ref{eq:r_rec}) describes in the first components the recurrence 
\begin{align*}
r_{N+1,k}= \beta_N r_{N,k} + r_{N-1,k} , \qquad k\in \{0,\ldots, N-2\}. 
\end{align*}
As a consequence, $r_{N+1,0}+r_{N+1,1}$ also satisfies this recurrence, which coincides with the recurrence for $b_{N+1}$ from (\ref{eq:BesselPoly_Recurrence}). Since $b_2(z)=r_{2,0}(z)+r_{2,1}(z)$ and  $b_3(z)=r_{3,0}(z)+r_{3,1}(z)$ can be verified by a direct calculation, we conclude that (\ref{eq:bN_from_rN0_rN1}) holds. Analogously, note that  $r_{N+1,0}-r_{N+1,1}$ satisfies the same recurrence, which is also valid for $\rho_N(z):=(-1)^N  b_N(-z)$ by
\begin{align*}
&\rho_{N+1}(z)=(-1)^{N+1}b_{N+1}(-z)
\\ 
&
=
 (-1)^{N+1}\Big( -(2N+1)z b_N(-z) + b_{N-1}(-z)\Big) 
\\
& = \underbrace{(2N+1) z}_{\beta_N(z)} \underbrace{(-1)^{N} b_N(-z)}_{\rho_N(z)}+ \underbrace{(-1)^{N-1} b_{N-1}(-z)}_{\rho_{N-1}(z)}.  
\end{align*}
Thus, since $b_2(-z)=r_{2,0}(z)-r_{2,1}(z)$ and $-b_3(-z)=r_{3,0}(z)-r_{3,1}(z)$ can also  be verified by a direct calculation, we additionally conclude that (\ref{eq:bNminus_from_rN0_rN1}) holds. 
\end{proof}

\section{Link to a result on the exponential ODE}\label{sec:linkToExpODE}
This  section examines the classical tau-based interpretation of Lanczos' tau method---first, in terms of a prototype example, then applying  it to an ODE on which $G(s)$ relies.

\subsection{Background: Lanczos' tau for ODEs}\label{sec:LanczosTau}
The exponential function 
\begin{align}
y(x)=\mathrm{exp}(x) 
\end{align}
is not only a canonical example for the Padé approximation. Its associated ODE
\begin{subequations} \label{eq:expODE}
\begin{align}
y'(x)&=y(x)
\\*
y(0)&=1
\end{align}
\end{subequations}
is also a standard example to which Lanczos' tau method is   applied in the literature. 

The idea behind Lanczos' tau method is as follows. 
Clearly, no polynomial of degree $N$ can solve (\ref{eq:expODE}) exactly since the derivative $y'(x)$ would have  
a lower degree than the polynomial $y(x)$  itself and thus cannot coincide. However, allowing a nonzero residual $y'(x)-y(x)$ that is a polynomial of degree $N$  makes the problem solvable. This residual is a priori chosen as some  basis polynomial $\tilde p_N(x)$ scaled by an unknown factor $\tau$. 
Altogether, in place of  $y'(x)-y(x)=0$ from (\ref{eq:expODE}), the modified problem 
\begin{subequations} \label{eq:expODEtau}
\begin{align} 
y'(x)-y(x)&=\tau \tilde p_N(x) \label{eq:expODEtaua}
\\*
y(0)&=1,  \label{eq:expODEtaub}
\end{align}
\end{subequations}
with an additional unknown $\tau\in \mathbb C$ is considered. This modified problem is solved exactly for a polynomial $y(x)$ of degree at most $N$, which is then treated as approximate solution for the original problem~(\ref{eq:expODE}). 

\subsection{Coordinate representation}
Consider a basis  $\{\tilde p_0, \ldots, \tilde p_N\}$ for the space of polynomials with at most degree $N$ in which the last basis function $\tilde p_N$ is the $N$-th degree polynomial from (\ref{eq:expODEtau}).  
Let 
\begin{align}
y(x)&=\sum_{k=0}^N c_k \tilde p_k(x). \label{eq:yPoly}
\end{align}
Using the differentiation matrix $\tilde D$ for the considered basis, see Def.~\ref{def:D}, the tau-modified problem (\ref{eq:expODEtaua}) becomes in terms of coefficients of $\tilde p_0,\ldots,\tilde p_N$
\begin{align}
\left(\begin{bmatrix} \tilde D_{0,0} & & \tilde D_{0,N}\\  \vdots & \cdots & \vdots  \\ \tilde D_{N,0}  && \tilde D_{N,N}\end{bmatrix} - I_{N+1}\right) 
\begin{bmatrix} c_0 \\ \vdots \\ c_N\end{bmatrix} 
\stackrel{(\ref{eq:expODEtaua})}= \begin{bmatrix} \\[-0.5em] 0_{N\times 1}\\[0.5em] \tau \end{bmatrix}. 
\end{align}
Since the unknown $\tau$ only appears in the last equation,  the  last row can be omitted when only the coordinates $(c_0,\ldots,c_N)$ are to be determined. In place of this last row, the boundary condition (\ref{eq:expODEtaub}), which in terms of the basis polynomials becomes  
\begin{align}
y(0)&=\begin{bmatrix} 
 \tilde p_0(0) & \cdots & \tilde p_N(0) 
\end{bmatrix} \begin{bmatrix} c_0 \\ \vdots \\ c_N\end{bmatrix}
\stackrel{(\ref{eq:expODEtaub})}= 1,
\end{align}
is appended. Denoting by $M_-$ the upper submatrix  of a matrix $M$  obtained from omitting the last row,
\begin{align}
M\in \mathbb C^{q\times r} \Rightarrow M_-:=M_{[1,\ldots,q-1;\;1,\ldots,r]}\in \mathbb C^{(q-1)\times r}, 
\end{align}
the $N+1$ unknowns $c_0,\ldots, c_N$  ($\tau$ does no longer occur) are determined from the $N+1$ equations 
\begin{align}\label{eq:LanczosTauExp}
\begin{bmatrix} &(\tilde D-I_{N+1})_-
\\
 \tilde p_0(0) & \cdots & \tilde p_N(0)
\end{bmatrix} \begin{bmatrix} c_0 \\ \vdots \\ c_N\end{bmatrix} = \begin{bmatrix} \\[-0.5em] 0_{N\times 1}\\[0.5em] 1 \end{bmatrix}.
\end{align}
The solution $(c_0,\ldots,c_N)$ of this system of equations yields the polynomial coordinates that determine  $y(x)$ via~(\ref{eq:yPoly}).

\subsection{Link to Padé of order $[M/N]$}
The classical monograph on Padé approximations by Baker and Graves-Morris \cite{Baker.1996} describes a link between  $[M/N]$ Padé approximants  with $M\geq N$ of the exponential function and   Lanczos' tau approach for the ODE (\ref{eq:expODE}).

The statement refers to (\ref{eq:expODEtau}) with polynomial degree $M$ and the polynomial $\tilde p_M(x)$ being chosen as\footnote{To be more precise, \cite {Baker.1996} relies on $x^{M-N} J_N^{(0,M-N)}(2 \tfrac x {x_{\max}}-1)$. By a symmetry property of Jacobi polynomials, see \cite[eq.~(4.8)]{Hesthaven.2007}, this is related to  (\ref{eq:gMN}) by  $(-1)^N g_{[M,N]}(x;x_{\max})$. We use the latter to establish the analogy to  (\ref{eq:vartheta}). The factor $(-1)^N$ is absorbed in the free parameter $\tau$ in Lem.~\ref{lem:expODELegendreTau}.}  
\begin{align} \label{eq:gMN}
g_{[M,N]}(x;x_{\max})&:= x^{M-N} J_N^{(M-N,0)}(1-2 \tfrac x {x_{\max}}), 
\end{align}
where $x_{\max}\in \mathbb C\setminus\{0\}$, $N\leq M$, and where 
$J_N^{(\alpha,\beta)}$ denotes the $N$-th   degree Jacobi polynomial with parameters $(\alpha,\beta)=(M-N,0)$. 
Importantly, $J_N^{(0,0)}(\cdot)=p_N(\cdot)$ simplifies to the $N$-th Legendre polynomial, and thus occurs in (\ref{eq:gMN}) if $N=M$ is chosen. 
The polynomial (\ref{eq:gMN}) can be evaluated for complex values of $x$. Henceforth, given  $x_{\max}\in \mathbb C$, the considered domain for $x$ is the line segment
\begin{align}
\mathcal X(x_{\max})=\{x\in \mathbb C: x=\alpha x_{\max},\alpha\in [0,1]\}. 
\end{align}

\begin{lemma}[{\cite[Sec.~10.3]{Baker.1996}\label{lem:expODELegendreTau}}]
Let $y(x;x_{\max})$ denote the polynomial solution of degree at most $M$ of 
\begin{align*}
y'(x)-y(x)&=\tau \, g_{[M,N]}(x;x_{\max}), 
\quad x\in\mathcal X(x_{\max}),  
\\
y(0) &= 1
\end{align*} 
with a free parameter $\tau\in \mathbb C$. Then, the solution\footnote{The polynomial solution $y(x;x_{\max})$ expanded in a monomial basis is analytically given in  \cite[eq.\ 3.16]{Baker.1996}, with the accompanying value of $\tau$ given in  \cite[eq.\ 3.18]{Baker.1996}.} $y(x;x_{\max})$ evaluated at $x=x_{\max}$ takes the value
\begin{align*}
y(x_{\max};x_{\max})=  \mathcal P_{[M/N]} \mathrm{exp}(x_{\max}).
\\[-3.5em]
\end{align*}
\fine
\end{lemma} 
Note that $y(x;x_{\max})$ with a fixed parameter value $x_{\max}$ but $x$ variable would be the polynomial approximation discussed in Sec.~\ref{sec:LanczosTau}. Instead, the statement considers  the boundary $x=x_{\max}$ and leaves  $x_{\max}$ variable. Due to the occurrence of $1/x_{\max}$ in the argument of the   basis polynomial (\ref{eq:gMN}), the solution is a rational function in $x_{\max}$.

\subsection{ODE for $G(s)$}\label{sec:ODEG}
To make use of the above result for ODEs, we consider the ODE by which $G(s)$ is derived from the operator-valued state-space description $(\mathscr A,\mathscr B, \mathscr C)$ from Sec.~\ref{sec:infinitedimDyn}. With a slight abuse of notation, $(\mathscr A,\mathscr B, \mathscr C)$ henceforth refer to the complexified operators, i.e., are defined on the complex domain.   
\begin{lemma}[{\cite[Cor.~7.2.9]{Curtain.2020}}]
Let $\mathscr A$ be the infinitesimal generator of a $C_0$-semigroup on a Hilbert space, and $\mathscr B$ and $\mathscr C$ be linear (not necessarily bounded) input and output operators with input and output Hilbert spaces $U$ and $Y$. Then the transfer function $G(s)$ is determined by 
\begin{align}
s \hat {\mathsf x} &= \mathscr A \hat {\mathsf x} + \mathscr B \hat u, \quad \hat {\mathsf x}\in D(\mathscr A), \hat u\in U \label{eq:GsemigroupX}
\\
\hat y &= \mathscr C \hat {\mathsf x} =: G(s) \hat u. \label{eq:GsemigroupY}
\end{align}
\fine
\end{lemma}
Let  $\hat {\mathsf x}=(\hat \phi(\cdot), \hat r)\in D(\mathscr A) $, which by Def.~\ref{def:infiniteDimOperators} requires that 
\begin{align}
\hat r&=\hat \phi(0). \label{eq:G_DA}
\end{align}
Using $\mathscr A$ and $\mathscr B$ from Def.~\ref{def:infiniteDimOperators}, (\ref{eq:GsemigroupX}) becomes  
\begin{align}
s \begin{bmatrix} \hat \phi(\cdot) \\ \hat r\end{bmatrix}  &= \begin{bmatrix} \hat \phi'(\cdot) \\ A_0 \hat r + A_1 \hat \phi(-\delay) \end{bmatrix} 
+
\begin{bmatrix} 0 \\ B \hat u \end{bmatrix}.   \label{eq:G_A}
\end{align}
Using $\mathscr C$  from Def.~\ref{def:infiniteDimOperators}, (\ref{eq:GsemigroupY}) becomes
\begin{align}
\hat y&= C_0 \hat r + C_1 \hat \phi(-\delay)   \quad  =: \quad G(s) \hat u.  \label{eq:G_y}
\end{align}
Since the derivative $\hat\phi'(\theta)$ occurs in the first row of (\ref{eq:G_A}), the problem involves an ODE in $\theta$, 
\begin{align}
\text{(a)}\quad 
&\left\{\begin{aligned}
s \hat \phi(\theta) &\stackrel{(\ref{eq:G_A})}= \hat \phi'(\theta) , \qquad \theta\in [-\delay,0)
\\
\hat \phi(0)  &\stackrel{(\ref{eq:G_DA})}= \hat r 
\end{aligned}\right.
\nonumber 
\\ 
&\qquad \Rightarrow \hat\phi(\theta)= \mathrm e^{s\theta}\hat r ,  \label{eq:expOrigin}
\end{align}
which gives rise to the exponential function. The second row of  (\ref{eq:G_A}) 
\begin{align*}
\text{(b)}\quad 
&\left\{\begin{aligned} s \hat r &\stackrel{(\ref{eq:G_A})}= A_0 \hat r + A_1 \hat \phi(-\delay) + B \hat u   
\end{aligned}\right.
\\
&\qquad \Rightarrow \hat r=\underbrace{(sI-A_0-A_1\mathrm e^{-s\delay})^{-1} B }_{=:R(s)}\hat u   \nonumber
\end{align*}
and the output relation 
\begin{align*}
\text{(c)}\quad 
&\left\{\begin{aligned} 
G(s) \hat u  &\stackrel{(\ref{eq:G_y})}= C_0 \hat r + C_1 \hat \phi(-\delay) 
\end{aligned}\right.
\\
&\qquad \Rightarrow G(s) =(C_0+C_1\mathrm e^{-s\delay})R(s)   \nonumber 
\end{align*}
are algebraic relations and lead to $G(s)$ from (\ref{eq:G}). 

\subsection{Using the link to Padé} 
Along the lines of (\ref{eq:expODEtau}), applying Lanczos' tau method to the ODE (a), means considering a modified problem denoted by (a') below.  
It is only a matter of rescaling to deduce the following statement from Lemma~\ref{lem:expODELegendreTau}. 
\begin{lemma} \label{lem:hatphi}
Let  $\delay>0$, $M\geq N$, and   $g_{[M,N]}$ be defined by (\ref{eq:gMN}).  Let $\hat \phi(\theta)$ be a polynomial solution of degree at most $M$ of 
\begin{align*}
\text{(a')}\quad 
&\left\{\begin{aligned}
\hat \phi'(\theta)- s \hat \phi(\theta) &= \tau_s\, 
g_{[M,N]}(\theta;-\delay), \quad \theta\in [-\delay,0]
\\
\hat \phi(0)&= \hat r\in \mathbb C^n
\end{aligned}\right.
\end{align*}
with a free parameter $\tau_s\in \mathbb C^n$. Then, the solution  evaluated 
 at the boundary $\theta=-\delay$ takes the value  
\begin{align} \label{eq:hatphiLanczos}
\hat \phi(-\delay)= \mathcal P_{[M/N]} \mathrm{exp} (-s \delay)\,\hat r .
\end{align}\fine
\end{lemma}
\begin{proof} If $s\in \mathbb C\setminus\{0\}$, substituting $x=s\theta$, $x_{\max}=s\theta_{\max}$ with $\theta_{\max}=-\delay$ in Lem.~\ref{lem:expODELegendreTau}, where
\begin{align*}
g_{[M,N]}(s\theta;-s\delay)&= s^{M-N} \theta^{M-N} J_N^{(M-N,0)}(1+2 \tfrac \theta {\delay})
\\
&= s^{M-N}  g_{[M,N]}(\theta;-\delay),
\end{align*} 
and introducing $\hat \phi(\theta):= y(s\theta) \, \hat r $  leads to the result. If $s=0$, the ODE becomes $\hat \phi'(\theta)=\tau_0 g_{[M,N]}(\theta;-\delay)$. Since $g_{[M,N]}(\theta;-\delay)$ is a polynomial of degree $M$ whereas $\hat \phi'$ has a degree of at most $(M-1)$, we have that $\tau_0=0$. Thus, $\hat \phi(\theta)\equiv\hat r$, which by $\mathcal P_{[M/N]} \mathrm{exp} (0)=1$ satisfies the assertion. 
\end{proof}

We thus have the following result.

\begin{theorem}\label{thm:equivalenceFromLanczosTau}
Let $M\geq N$. Consider Lanczos' tau approach w.r.t.\ $g_{[M,N]}(\theta;-\delay)$ from (\ref{eq:gMN}) applied to the problem (a)-(c) from Sec.~\ref{sec:ODEG}, i.e., consider (a') and (b)-(c). The  solution is the transfer function $G(s)$ with the exponential terms replaced by their type $[M/N]$ Padé approximants. \fine
\end{theorem}
\begin{proof}
Using (\ref{eq:hatphiLanczos}) in the algebraic relations (b)-(c)  from Sec.~\ref{sec:ODEG} yields
\begin{align*}
R_{[M,N]}(s)&=(sI-A_0-A_1 \mathcal P_{[M/N]} \mathrm{exp} (-s \delay))^{-1} B  
\\
G_{[M,N]}(s)&=(C_0+C_1  \mathcal P_{[M/N]} \mathrm{exp} (-s \delay))R_{[M/N]} (s).     \nonumber   
\end{align*}
\end{proof}

\subsection{Recovering the Legendre-tau matrices}

Let  $\hat \phi(\theta)=\sum c_k\tilde p_k(\theta)$ with a polynomial basis   $\{\tilde p_0,\ldots,\tilde p_M\}$ for which  $\tilde p_M(\theta)=g_{[M,N]}(\theta;-\delay)$.  
Along the lines of (\ref{eq:LanczosTauExp}), the modified problem (a') from Lemma~\ref{lem:hatphi} becomes in terms of coordinates
\begin{align*}
\left(\begin{bmatrix}& \hspace{-3cm} (\tilde D-sI_{M+1})_{-}\hspace{-3cm} &
\\
 \tilde p_0(0) & \cdots &\tilde p_M(0)
\end{bmatrix} \otimes I_n \right) \begin{bmatrix} c_0 \\ \vdots \\ c_M\end{bmatrix} = \begin{bmatrix} \\[-0.5em] 0_{Mn\times 1}\\[0.5em] \hat r \end{bmatrix}. 
\end{align*}  
We can omit the last row  by substituting any occurrence of $\hat r$ in (b)-(c) from Sec.~\ref{sec:ODEG}  by  $\sum c_k \tilde p_k(0)$.  Collecting  dependencies on $s$ on the left gives, for (a') and (b),  
\begin{align}
&s\underbrace{\left(\begin{bmatrix}  & \hspace{-3cm}(I_{M+1})_{-}  \hspace{-3cm} & \\ \tilde p_0(0) & \cdots & \tilde p_M(0) \end{bmatrix}  \otimes I_n 
 \right)}_{=:\tilde E} 
\begin{bmatrix} c_0 \\ \vdots \\ c_M\end{bmatrix} 
\label{eq:LanczosTauMatrices}\\*
&= \underbrace{\begin{bmatrix} &\hspace{-3cm} \tilde D_{-}\otimes I_n \hspace{-3cm} &
\\ L_A  (\tilde p_0(\cdot)) & \cdots & L_A (\tilde p_M(\cdot)) \end{bmatrix}}_{=:\tilde A}
\begin{bmatrix} c_0 \\ \vdots \\ c_M\end{bmatrix}  + \underbrace{\begin{bmatrix} 0_{Mn\times m} \\ B \end{bmatrix}}_{=:\tilde B} \hat u , 
\nonumber
\end{align}
where $L_A(\tilde p_k(\cdot))=A_0 \tilde p_k(0)+ A_1 \tilde p_k(-\delay)$. Finally, (c) is
\begin{align}
\hat y &= \underbrace{\begin{bmatrix} 
  L_C  (\tilde p_0(\cdot)) & \cdots & L_C (\tilde p_M (\cdot)) \end{bmatrix}}_{=:\tilde C}
\begin{bmatrix} c_0 \\ \vdots \\ c_M\end{bmatrix} ,  
\label{eq:LanczosTauMatricesY}
\end{align}
where  $L_C(\tilde p_k(\cdot))=C_0 \tilde p_k(0) + C_1 \tilde p_k(-\delay)$.
If $M=N$,  
\begin{align*}
\tilde p_M (\theta) =  g_{[N,N]}(\theta;-\delay)=J_N^{(0,0)}(\vartheta(\theta))= p_N(\vartheta(\theta)). 
\end{align*}
If the remaining $M=N$ basis functions are chosen as 
\begin{align*}
\tilde p_0(\theta)=p_0(\vartheta(\theta)),\quad \ldots,\quad \tilde p_{M-1}(\theta)=p_{N-1}(\vartheta(\theta)),
\end{align*} then, using (\ref{eq:pkright}) in (\ref{eq:LanczosTauMatrices}) and (\ref{eq:LanczosTauMatricesY}),   
\begin{align}
\tilde E^{-1} \tilde A= A_{cc}, \quad \tilde E^{-1} \tilde B= B_c, \quad  \tilde C=C_c 
\end{align} 
recovers the Legendre-tau matrices defined in Def.~\ref{def:Acc}.

\section*{Acknowledgements}
The author thanks an  anonymous reviewer for a helpful suggestion that led to a more direct proof of Lemma~\ref{lem:besselPoly_r1r2}.

{\small  \sffamily
\bibliographystyle{IEEEtran}
\bibliography{Literatur}
}

\end{document}